\documentclass[11pt]{article}

\usepackage[margin=1in]{geometry}
\usepackage{amsmath,amssymb,amsthm}
\usepackage{graphicx}
\usepackage{booktabs}
\usepackage{bm}
\usepackage[round,authoryear]{natbib}
\usepackage[colorlinks,citecolor=blue,linkcolor=blue,urlcolor=blue]{hyperref}
\newcommand{\doi}[1]{\url{https://doi.org/#1}}

\newcommand{\R}{\mathbb{R}}
\newcommand{\N}{\mathbb{N}}

\newcommand{\E}{\mathbb{E}}
\newcommand{\Prob}{\mathbb{P}}
\newcommand{\Pn}{\mathbb{P}_n}
\newcommand{\Var}{\operatorname{Var}}
\newcommand{\MSE}{\operatorname{MSE}}
\newcommand{\Bin}{\operatorname{Binomial}}
\newcommand{\IF}{\operatorname{IF}}
\newcommand{\ind}{\mathbf{1}}
\newcommand{\hW}{\hat h^{\mathrm W}_k}

\theoremstyle{definition}
\newtheorem{theorem}{Theorem}
\newtheorem{proposition}{Proposition}

\newtheorem{assumption}{Assumption}
\theoremstyle{remark}
\newtheorem{remark}{Remark}

\begin{document}

\title{The $h$-index as an estimator: efficiency, robustness and threshold decisions}
\author{Tom Chen\thanks{Email: \texttt{tchen@hsph.harvard.edu}. ORCID: \href{https://orcid.org/0000-0002-5301-5447}{0000-0002-5301-5447}.}\\[4pt]
\small Department of Population Medicine, Harvard Pilgrim Health Care Institute\\
\small and Harvard Medical School, Boston, MA 02215, U.S.A.\\
\small Department of Biostatistics, Harvard T.\,H.\ Chan School of Public Health,\\
\small Boston, MA 02115, U.S.A.}
\date{}
\renewcommand{\thefootnote}{\fnsymbol{footnote}}
\maketitle
\renewcommand{\thefootnote}{\arabic{footnote}}
\setcounter{footnote}{0}

\begin{abstract}
The $h$-index, the largest $k$ such that $k$ of a scholar's papers have at least $k$ citations, is widely used in hiring and promotion as a fixed measure of a scholar's citation record, but many overlook that it is an estimate. If a scholar's $n$ citation counts are independent draws of a random variable $X$, the $h$-index is the empirical counterpart $H_n$ of a population index $h_n$ defined by $n\,\Prob(X>h_n)=h_n$. Estimating the distribution of $X$ can give a more precise index, but precision need not make threshold decisions, say for promotion or tenure recommendations, more reliable. Under conditions on the tail and on a correctly specified working model with power-law tail index $\alpha$, we show that the variance of a maximum-likelihood plug-in estimator $\hat h_n$, which attains the H\'ajek--Le Cam bound, vanishes relative to $\Var(H_n)$ at the rate $n^{-\alpha/(1+\alpha)}\log^2 n$. A misspecified tail, however, gives $\hat h_n$ an error $\Omega_p(h_n)$ against $\mathcal{O}_p(h_n^{1/2})$ for $H_n$. Nevertheless, in our simulation studies even misspecified plug-in estimators of flexible models such as the Burr XII distribution generally have smaller mean squared error than $H_n$, and plug-in threshold rules err less often than $H_n$ on records whose $h$-index equals the threshold. Among $4603$ close calls in the 2016--2018 Italian \emph{Abilitazione Scientifica Nazionale} (ASN), where the $h$-index decided whether a candidate met the bibliometric requirement, most plug-in estimators change $13$--$17\%$ of the decisions made with $H_n$, most of them from pass to fail. %
\end{abstract}

\medskip


\section{Introduction}\label{sec:intro}

The $h$-index of a scholar is the largest $k$ such that $k$ of the scholar's papers have each been cited at least $k$ times \citep{hirsch2005}. The $h$-index has become widely used \citep{woeginger2008,beirlant2010}, and some recruiters and universities use it in hiring and promotion, sometimes as a fixed threshold \citep{hicks2015,cerchiello2016}. In this use the $h$-index is read as a fixed measure of a scholar's citation record, so that an index of, say, $9$ against a promotion threshold of $10$ counts as a fail. It is easy to overlook that the index is also an estimate. This is consequential because the papers a scholar has written, and the citations they have received so far, are one realization of a process that could have produced other counts, as a different editorial decision on one paper would. %

\begin{figure}[t]
\centering
\includegraphics[width=\linewidth]{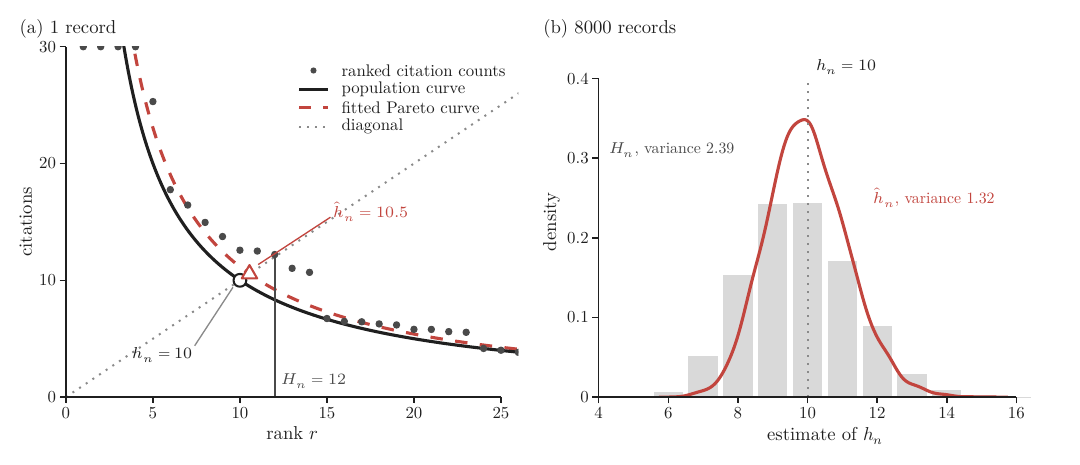}
\caption{Empirical and population indices as crossings with the diagonal, for Pareto citation counts with $S(x)=x^{-1}$ and $n=100$, so that $h_n=10$. (a) $1$ simulated record, its ranked counts (those above $30$ drawn at $30$), the population quantile curve $r\mapsto F^{\leftarrow}(1-r/n)$ and the fitted Pareto curve. (b) Distributions of $H_n$ and of the Pareto plug-in estimator $\hat h_n=n^{1/(1+\hat\alpha)}$ over $8000$ records.}
\label{fig:crossing}
\end{figure}

We make the estimation view explicit by modeling the \emph{citation record} as citation counts $X_1,\dots,X_n \overset{\text{iid}}{\sim} F$. The estimand is the \emph{population index} $h_n$ that solves the \emph{crossing equation} $n\,\Prob(X>h_n)=h_n$, the population analogue of Hirsch's definition with the number of papers cited more than $h$ times replaced by its expectation. For a continuous citation distribution, $h_n$ is the theoretical $h$-index of \citet{beirlant2010}. Every estimate of $F$ can be plugged into the crossing equation to give an estimate of $h_n$. Let $N_n(k)=\sum_{i=1}^n\ind\{X_i\ge k\}$ be the number of papers cited at least $k$ times; the \emph{empirical index} is then
\[
H_n=\max\{k\in\N_0:N_n(k)\ge k\}.
\] For integer counts we use $\Prob(X\ge h)$ in place of $\Prob(X>h)$ (Section~\ref{sec:setup}), and the empirical index is then the plug-in estimator of $h_n$ under the empirical distribution of the record, just as the sample median is the plug-in estimator of the population median (Figure~\ref{fig:crossing}), with the largest integer crossing in place of a root, since the empirical crossing equation need not be solvable exactly.

The empirical index therefore varies from record to record even for the same scholar. For a scholar with, say, $n=100$ papers and Pareto citation counts with survival function $S(x)=x^{-1}$ for $x\ge1$, the population index is $h_n=10$, yet the exact distribution of Section~\ref{sec:setup} gives $\Prob(7\le H_n\le12)\approx0.95$ and $\Prob(H_n\le9)\approx0.45$. Such a scholar will fail a promotion rule that requires $H_n\ge10$ almost half the time, although the population index meets the threshold. %

\citet{beirlant2010} described the distribution of $H_n$ as not yet understood when they proved that it is asymptotically normal about $h_n$ for a continuous citation distribution, and \citet{pratelli2012} later gave the exact distribution and a consistent nonparametric variance estimator for integer counts \citep[see also][]{baccini2012}. For a power-law tail with index $\alpha$, regularly varying and satisfying the von Mises condition in the sense of Section~\ref{sec:setup}, the empirical index satisfies
\begin{equation}\label{eq:varlaw}
\Var(H_n)\sim\frac{h_n}{(1+\alpha)^2},
\end{equation}
which diverges with $h_n$. Hence $H_n$ becomes more variable as the record lengthens. %

Part of the variance~\eqref{eq:varlaw} comes from the information the empirical index discards, since $H_n$ is unchanged when a count $X_i\ge H_n+1$ is increased. For a scholar with, say, $H_n=20$, the most cited paper contributes the same whether it has $21$ citations or $1000$. Under a model for the upper tail, however, the magnitudes of these counts contain additional information about $h_n$. %

The empirical index is determined by the upper order statistics near rank $h_n$, that is, by sample quantiles of tail probability $h_n/n$, a probability that vanishes as $n$ grows. In extreme-value theory such quantiles have long been compared with quantiles extrapolated from a fitted tail \citep{weissman1978,dekkers1989,dehaan2006}. In bibliometrics, closed-form formulas for the $h$-index under power-law models, and compound count models, have been fitted to citation records \citep{burrell2013,cerchiello2014,bertoli2017}, model-based indices have been proposed \citep{cerchiello2016}, and other theoretical work concerns the limiting shape of the rank-ordered counts \citep{bogachev2015,canfield1998} and axiomatic treatments of the choice of index \citep{woeginger2008,egghe2006}. Yet to our knowledge none of these studies compares the sampling variance of a model-based estimator with that of $H_n$. %

For a correctly specified parametric model $\{F_\theta\}$ with maximum-likelihood estimator (MLE) $\hat\theta$, we show that the plug-in estimator $\hat h_n=h_n(\hat\theta)$, the root of the crossing equation under $F_{\hat\theta}$, satisfies $\Var(\hat h_n)/\Var(H_n)\sim K_\theta\,n^{-\alpha/(1+\alpha)}\log^2 n\to0$ for a constant $K_\theta>0$ and attains the H\'ajek--Le Cam bound for $h_n$. The vanishing ratio differs from the familiar comparison between a sample quantile at a fixed probability and the MLE of that quantile, where the variance ratio tends to a positive constant. Here two things move with $n$: the target $h_n$ grows like $n^{1/(1+\alpha)}$, and the tail probability $h_n/n$ at which it sits shrinks. Ignoring the magnitudes of the counts above $H_n$ lowers the efficiency of $H_n$ but bounds its sensitivity: replacing a single count, even by $10^9$, changes $H_n$ by at most one. %

When the working model misspecifies the tail constant $C$ or the tail index $\alpha$ of $S(x)\sim Cx^{-\alpha}$, the plug-in estimator has an error $\Omega_p(h_n)$ (Proposition~\ref{prop:misspec}; $\Omega_p$ is defined in Section~\ref{sec:setup}), whereas $H_n-h_n=\mathcal{O}_p(h_n^{1/2})$. However, real citation records are short, with a median of $16$ papers in the habilitation data of Section~\ref{sec:asn}, and for such lengths the variance reduction can outweigh the bias. Since we do not regard any of the working models we fit (Pareto, lognormal, Burr XII and negative binomial) as correct for real citation records, we compare the estimators in simulations from eight distributions, six of which are not special cases of any working model. Our simulation studies show that flexible models such as the Burr XII distribution generally give plug-in estimators that improve on $H_n$ in mean squared error (MSE), on long records as well as short ones. On short records this reduction holds whether the shape parameters of the working model are fitted to the record or pooled from the records of other scholars (Section~\ref{sec:pool}). %

Yet in hiring and promotion reviews the $h$-index matters through threshold decisions, such as whether a candidate reaches the index a committee requires, and there precision helps less than one might expect. Assessment rules based on an $h$-index threshold $t$ estimate the \emph{population decision} $\ind\{h_n\ge t\}$ by the \emph{empirical threshold rule} $\ind\{H_n\ge t\}$. For a scholar with population index equal to the threshold, the empirical threshold rule passes about half the time, and an approximately median-unbiased plug-in estimator falls below $t$ about half the time as well, however efficient it is (Section~\ref{sec:setup}). By contrast, records with an empirical index equal to the threshold mix scholars with population indices on either side of it, and on such records a plug-in rule can err less often than the empirical threshold rule. %

We compare the threshold rules by simulation and in the Italian \emph{Abilitazione Scientifica Nazionale} (ASN), the national habilitation required for appointment as associate or full professor. In those data we separate the changes in pass-fail decisions that a plug-in estimator makes relative to $H_n$ from those that resampling a candidate's own papers with replacement would produce in the decision of $H_n$.

The new results, relative to the exact distribution of \citet{pratelli2012} and to extreme-value theory \citep{dehaan2006}, are the efficiency theorem, in which both the target and its tail probability move with $n$, the dichotomy under misspecification, the Hill--Weissman plug-in estimator with $k$ chosen from the same record, and the comparison of threshold rules. Section~\ref{sec:setup} gives the exact distribution of the empirical index, Section~\ref{sec:eff} the efficiency theorem and the sensitivity of the estimators to a single count, and Section~\ref{sec:misspec} misspecification and two responses to it, a Hill--Weissman plug-in estimator and plug-in estimators that pool shapes across records. Sections~\ref{sec:sim} to~\ref{sec:disc} report the simulation study and the habilitation analysis and discuss the choice of estimator and of threshold rule. Proofs can be found in Appendix~\ref{app:proofs}, and secondary results in the Supplementary Material. %

\section{Exact distribution of the empirical index}\label{sec:setup}

The probability that an assessment rule $H_n\ge t$ passes a candidate is a binomial tail probability, so it can be computed exactly for every record length, as can the whole distribution of the empirical index. Let $X_1,\dots,X_n$ be iid citation counts with distribution function $F$, quantile function $F^{\leftarrow}(q)=\inf\{x:F(x)\ge q\}$, density $f$ where it exists, survival function $S(x)=\Prob(X>x)$, and left-continuous survival function $S^-(x)=\Prob(X\ge x)=1-F(x^-)$. Given a random variable $X$, $X\sim F$ means that $X$ has distribution $F$. For real sequences, $a_n\sim b_n$ means $a_n/b_n\to1$, and $a_n\asymp b_n$ means that this ratio is bounded away from zero and infinity; $a_n=\Omega(b_n)$ means $\liminf|a_n|/b_n>0$, and $Z_n=\Omega_p(b_n)$ means $\Prob(|Z_n|\ge c\,b_n)\to1$ for some $c>0$.
The exceedance count at level $u$ is binomial, $N_n(u)=\sum_{i=1}^n \ind\{X_i\ge u\}\sim\Bin(n,S^-(u))$.
On the integer lattice $S^-(u)=S(u-1)$, and for continuous distributions the two functions coincide. For integer counts the population index $h_n$ is taken to be the root of $nS^-(h)=h$, the population analogue of $N_n(k)\ge k$, with $\log S^-$ interpolated linearly between integers.
Let $\eta$, the \emph{elasticity} of the survival function, be defined by $\eta(x)=-x(\log S)'(x)=xf(x)/S(x)$, which is the hazard rate of $\log X$ at $\log x$, and a tail that is regularly varying with tail index $\alpha$, that is, $S(xy)/S(x)\to y^{-\alpha}$ as $x\to\infty$ for every $y>0$, satisfies the von Mises condition if $\eta(x)\to\alpha$ \citep{dehaan2006}. For integer counts the discrete analogue of the von Mises condition is $k\,p(k)/S^-(k)\to\alpha$ with $p(k)=\Prob(X=k)$. %

Since $N_n(k)$ is nonincreasing in $k$, the set $\{k\in\N_0:N_n(k)\ge k\}$ equals $\{0,1,\dots,H_n\}$, so $H_n\ge k$ if and only if $N_n(k)\ge k$. Hence, for every integer $k\ge0$,
\[
\Prob(H_n\ge k)=\Prob\{\Bin(n,S^-(k))\ge k\},\qquad
\E[H_n]=\sum_{k\ge1}\Prob\{\Bin(n,S^-(k))\ge k\}.
\]
These identities give the exact distribution of \citet{pratelli2012}, from which the exact variance of $H_n$ can easily be computed.

For an integer threshold $t$, the first identity with $k=t$ gives the probability $\Prob\{\Bin(n,S^-(t))\ge t\}$ that the empirical threshold rule $\ind\{H_n\ge t\}$ passes a record. By contrast, the population decision $\ind\{h_n\ge t\}$ equals one exactly when $nS^-(t)\ge t$. When $h_n=t$, so that $nS^-(t)=t$, the rule passes the record with probability $\Prob\{\Bin(n,t/n)\ge t\}\ge1/2$, because a binomial distribution with integer mean always has median equal to the mean \citep{kaas1980}.

This probability tends to $1/2$ as $t$ grows with $t/n$ bounded away from one, by the central limit theorem. For instance, a scholar with $16$ papers, the median record length in the habilitation data of Section~\ref{sec:asn}, and $h_n=t=7$ will pass with probability $\Prob\{\Bin(16,7/16)\ge7\}\approx0.60$, and a scholar with $100$ papers and $h_n=t=10$ with probability $\Prob\{\Bin(100,1/10)\ge10\}\approx0.55$. The empirical threshold rule is thus close to a coin toss for a scholar whose population index equals the threshold.

For the Pareto records of Figure~\ref{fig:crossing}, with $n=100$ and $h_n=10$, the plug-in estimator $\hat h_n$ of the Pareto model has $0.55$ times the variance of $H_n$ (Section~\ref{sec:effcs}). Nevertheless, the probability that the plug-in rule $\ind\{\hat h_n\ge10\}$ passes a scholar with $h_n=10$ is $0.49$, as against $0.55$ for the empirical threshold rule. More generally, a plug-in estimator that is approximately median-unbiased for $h_n$ and has negligible probability mass at $h_n$ falls below $t=h_n$ about half the time, however small its variance. %
The plug-in rule classifies more accurately mostly below the threshold, since the probability that it wrongly passes a scholar with $h_n=9$ is $0.168$, against $0.280$ for the empirical threshold rule, and the two rules also have nearly equal probabilities, $0.217$ and $0.225$, of wrongly failing a scholar with $h_n=11$.

In a simple heuristic for the variance formula~\eqref{eq:varlaw}, random fluctuations in the exceedance count $N_n(h_n)$ shift the crossing that defines $H_n$ by an amount that depends on the local slope. For a regularly varying tail with index $\alpha$, the slope of $h\mapsto nS(h)-h$ at the root $h_n$ is $-\{1+\eta(h_n)\}$, which converges to $-(1+\alpha)$ under the von Mises condition. The count $N_n(h_n)$ has variance $h_n(1-h_n/n)\sim h_n$. Dividing this variance by the squared slope gives~\eqref{eq:varlaw}, and Section~\ref{sec:eff} states the conditions under which the formula holds. %

\section{Efficiency and sensitivity to single counts}\label{sec:eff}

\subsection{Efficiency under correct specification}\label{sec:effcs}

Because $H_n$ ignores the magnitudes of the counts above it, an estimator that uses them can have variance far below the variance~\eqref{eq:varlaw} of $H_n$, and we show that under a correctly specified model the MLE plug-in estimator $\hat h_n=h_n(\hat\theta)$ does, where $h_n(\theta)$ denotes the root of the crossing equation under the member $F_\theta$ of a prespecified parametric model $\{F_\theta\}$. To measure the plug-in estimator against the variance formula~\eqref{eq:varlaw} as the record grows, we assume that the survival function of the citation distribution belongs to Hall's class \citep{hall1982,hallwelsh1985} with tail index $\alpha$, tail constant $C$ and second-order exponent $\beta$, %
\begin{equation}\label{eq:hall}
S(x)=C\,x^{-\alpha}\{1+\mathcal{O}(x^{-\beta})\},\qquad x\ge1,\quad \alpha,\beta,C>0.
\end{equation}
In Hall's class~\eqref{eq:hall}, the estimand $h_n$ satisfies %
\begin{equation}\label{eq:hn}
h_n=(C\,n)^{1/(1+\alpha)}\{1+o(1)\}\;\asymp\;n^{1/(1+\alpha)}\to\infty.
\end{equation}
In particular, four of the models in this paper belong to Hall's class: the single-parameter Pareto $S(x)=x^{-\alpha}$ (with $C=1$ and $\beta=\infty$), the Lomax $S(x)=(1+x/\sigma)^{-\alpha}$, the discrete zeta distribution (Supplementary Section~S3), and the Burr XII model
$S(x)=\{1+(x/\sigma)^{c_1}\}^{-c_2}$ with scale $\sigma>0$ and shape parameters $c_1,c_2>0$, so that the tail index is $\alpha=c_1c_2$. In the Pareto model, the plug-in estimator can be written in the convenient closed form
\[
\hat h_n=n^{1/(1+\hat\alpha)},\qquad \hat\alpha^{-1}=\Pn\log X,
\]
where $\hat\alpha$ is the known-scale Hill estimator \citep{hill1975,beirlant2004} and $\Pn\phi=n^{-1}\sum_{i=1}^n \phi(X_i)$ is the empirical measure.

\begin{assumption}[Regularity]\label{ass:reg}
The survival function of the citation distribution belongs to Hall's class~\eqref{eq:hall} with a differentiable second-order term \citep{hallwelsh1985} and is embedded in a regular parametric model $\{F_\theta\}$ indexed by $\theta\in\Theta\subseteq\R^d$, with an identifiable, continuously differentiable tail index $\alpha=\alpha(\theta)$, and the following conditions hold. %
\begin{enumerate}
\item[(R1)] The empirical index satisfies $\Var(H_n)\sim h_n/(1+\alpha)^2$.
\item[(R2)] The population index $h_n(\theta)$ is a differentiable function of $\theta$, with
$\nabla_\theta\log h_n=-\{\log n/(1+\alpha)^2\}\nabla_\theta\alpha+\mathcal{O}(1)$.
\item[(R3)] At an interior $\theta$ with nonsingular Fisher information $I(\theta)$ and $\nabla_\theta\alpha\neq0$, the MLE satisfies $\sqrt n(\hat\theta-\theta)\overset{\mathcal D}{\rightarrow}N(0,I(\theta)^{-1})$, $n\,\mathrm{Cov}(\hat\theta)\to I(\theta)^{-1}$ and
$n\Var(\hat\alpha)\to(\nabla_\theta\alpha)^\top I(\theta)^{-1}(\nabla_\theta\alpha)$.
\item[(R4)] The remainder of the delta-method expansion of $h_n(\hat\theta)$ has squared $L^2$ norm of smaller order than the leading variance, and $\mathrm{Bias}(\hat h_n)^2=o\{\Var(\hat h_n)\}$.
\end{enumerate}
\end{assumption}

Condition (R1) is the variance formula~\eqref{eq:varlaw}. Under the von Mises condition, \citet{beirlant2010} prove that $(H_n-h_n)/h_n^{1/2}$ is asymptotically normal with variance $(1+\alpha)^{-2}$, and (R1) adds the uniform integrability needed to pass from this limit to the variance. The elasticities of the Pareto, Lomax and Burr XII models can be found in Supplementary Section~S3, where (R2) and (R3) are checked for them and (R4) is reduced to moment control of the MLE. For integer counts, the von Mises condition is replaced by the discrete analogue (Section~\ref{sec:setup}).

\begin{theorem}[Asymptotic relative efficiency]\label{thm:are}
Let Assumption~\ref{ass:reg} hold, and let $v_\alpha$ be the limit of $n\Var(\hat\alpha)$ in (R3), so that $v_\alpha=(\nabla_\theta\alpha)^\top I(\theta)^{-1}(\nabla_\theta\alpha)$.
\begin{enumerate}
\item[(i)] The variance ratio satisfies
\begin{equation}\label{eq:Ktheta}
\frac{\Var(\hat h_n)}{\Var(H_n)}\;\sim\;K_\theta\,n^{-\alpha/(1+\alpha)}\log^2 n\;\longrightarrow\;0,
\qquad
K_\theta=\frac{C^{1/(1+\alpha)}\,v_\alpha}{(1+\alpha)^2},
\end{equation}
and the MSE satisfies $\MSE(\hat h_n)\sim\Var(\hat h_n)$. For the single-parameter Pareto, $C=1$ and $v_\alpha=\alpha^2$, so
\[
\frac{\Var(\hat h_n)}{\Var(H_n)}\;\sim\;\frac{\alpha^2}{(1+\alpha)^2}\,n^{-\alpha/(1+\alpha)}\log^2 n
\;=\;\frac{\alpha^2 h_n\log^2 h_n}{n}.
\]
\item[(ii)] Suppose that the model is locally asymptotically normal at $\theta$ with score $\dot\ell_\theta$, that $\hat\theta$ is asymptotically linear at $\theta$ with influence function $I(\theta)^{-1}\dot\ell_\theta$, and that, for every fixed $g\in\R^d$,
\[
\frac{\sqrt n\{h_n(\theta+g/\sqrt n)-h_n(\theta)\}}{h_n(\theta)\log n}\longrightarrow a^\top g,\qquad a=-\frac{\nabla_\theta\alpha}{(1+\alpha)^2}.
\]
Then for every estimator sequence $T_n$ of $h_n(\theta)$ that is regular at the rate $r_n=\sqrt n/\{h_n(\theta)\log n\}$, that is, for which $r_n\{T_n-h_n(\theta+g/\sqrt n)\}$ converges in distribution under $\theta+g/\sqrt n$ to a limit that does not depend on $g$, for every fixed $g\in\R^d$, the H\'ajek--Le Cam convolution theorem gives
\[
\liminf_{n\to\infty}\frac{n\,\Var(T_n)}{h_n^2\log^2 n}\;\ge\;\frac{v_\alpha}{(1+\alpha)^4},
\]
and the MLE plug-in estimator $\hat h_n$ attains this bound.
\end{enumerate}
\end{theorem}

The plug-in estimator thus gains precision from the count magnitudes that $H_n$ discards, a classical theme in comparisons of estimators based on a few order statistics with full-sample estimators \citep{chernoff1967}. Since $H_n$ depends on the record only through the upper order statistics near rank $h_n$, the empirical index has standard deviation $\asymp h_n^{1/2}$, as does the exceedance count $N_n(h_n)$. %
The plug-in estimator instead uses all $n$ observations to estimate the tail index with a standard error of order $n^{-1/2}$, and in a minimal exponential family it can be written as a function of $n$ and the canonical sufficient statistic. In contrast, no fixed finite collection of additive summaries $\sum_i\phi_j(X_i)$ with continuously differentiable $\phi_j$ and linearly independent $\phi_j'$ determines $H_n$ on all real-valued records, and no fixed finite collection of power sums determines it on integer records (Supplementary Sections~S1 and~S2). %

Extrapolation from the tail index to $h_n$ multiplies the error in $\hat\alpha$ by $|dh_n/d\alpha|\asymp h_n\log n$, and even for short records this cost is serious, since $\log^2 n\approx7.7$ already when $n=16$. The resulting variance,
\[
\Var(\hat h_n)\asymp n^{(1-\alpha)/(1+\alpha)}\log^2 n,
\]
vanishes only for $\alpha>1$ and diverges for $0<\alpha\le1$, but even then it is $o\{\Var(H_n)\}$, since $\Var(H_n)\asymp n^{1/(1+\alpha)}$ diverges faster for every $\alpha>0$. For Pareto citation counts with $\alpha=1$, the simulated variance ratio is $0.55$ when $n=100$ and $0.22$ when $n=10^4$, against $0.53$ and $0.21$ from the leading term of Theorem~\ref{thm:are} (Supplementary Section~S3), a useful approximation already for $n=100$.

Furthermore, part (i) of Theorem~\ref{thm:are} extends to zeta counts (Supplementary Section~S3). %

\begin{remark}[Other indices and light tails]\label{rem:scope}
The $h$- and $w$-indices belong to a family in which the level of the exceedance count grows with the index. For fixed $b>0$, the index $R_{b,n}=\max\{k\in\N_0:N_n(bk)\ge k\}$ reduces to $H_n$ at $b=1$ and to the $w$-index at $b=10$. The identities of Section~\ref{sec:setup} hold with $N_n(bk)$ in place of $N_n(k)$, the corresponding population quantity $r_n$ solves $nS(br)=r$, and the theory of this section also extends to $R_{b,n}$ with $r_n$ in place of $h_n$; in particular $\Var(R_{b,n})\sim r_n/(1+\alpha)^2$ for every fixed $b$. Exceedance counts at a fixed level lie outside this family. The $i_{10}$-index $i_{10}=N_n(10)$ is binomial with sampling error of order $\sqrt n$ about $nS^-(10)$, and under a correctly specified, locally asymptotically normal model with nonsingular information and $\nabla_\theta S^-_\theta(10)\ne0$, a regular plug-in estimator can reduce its variance by at most a constant factor. The vanishing variance ratio of Theorem~\ref{thm:are} therefore requires an exceedance level that grows with the record length. Furthermore, Theorem~\ref{thm:are} uses $\Var(H_n)\to\infty$, which fails for the geometric distribution, where, perhaps surprisingly, the ratio tends to zero (Supplementary Section~S3).
\end{remark}

\subsection{Sensitivity to a single count}\label{sec:contam}

The $h$-index is commonly described as robust \citep{vanclay2007}, in the sense that it is insensitive both to a set of uncited or lowly cited papers and to a few very highly cited ones \citep{egghe2006,eggherousseau2006}, although the second insensitivity has also been counted as a drawback \citep{egghe2006,bornmann2009}. This insensitivity has a precise form, since a change in a single count, such as a recording error or new citations to a highly cited paper, changes each exceedance count $N_n(u)$, and hence $H_n$, by at most one (Proposition~\ref{prop:stable}). %

\begin{proposition}[Bounded sensitivity]\label{prop:stable}
Changing a single citation count changes the index $R_{b,n}$ of Remark~\ref{rem:scope} by at most one, however large the change. In particular, it changes the empirical $h$-index $H_n$ by at most one. The bound does not depend on $n$ or on the citation distribution.
\end{proposition}

The plug-in estimator has no such guarantee, and a natural tool to compare the sensitivity of the two estimators to a single count is the influence function \citep{hampel1974}. Let the index functional $h_n(F)$ be defined by $nS_F\{h_n(F)\}=h_n(F)$, and let the Pareto plug-in functional be
\[
\tilde h_n(F)=h_n\{\alpha(F)\},\qquad \alpha(F)=\Bigl\{\int\log x\,dF(x)\Bigr\}^{-1},
\]
which evaluates the Pareto population index $h_n(\alpha)=n^{1/(1+\alpha)}$ at the tail-index functional $\alpha(F)$. For a functional $T$ of the citation distribution $F$, let the influence function and gross-error sensitivity be defined as follows: %
\[
\IF(x;T,F)=\left.\frac{d}{d\varepsilon}T\{(1-\varepsilon)F+\varepsilon\delta_x\}\right|_{\varepsilon=0},
\qquad
\mathrm{GES}(T)=\sup_x|\IF(x;T,F)|.
\]

\begin{proposition}[Influence functions of the index and plug-in functionals]\label{prop:if}
Under the Pareto model, the index functional, whose empirical version is $H_n$, has influence function
\[
\IF(x;h_n,F)=\frac{n\,\ind\{x> h_n\}-h_n}{1+\alpha}\quad(x\ne h_n),\qquad
\mathrm{GES}(h_n)=\frac{\max(h_n,n-h_n)}{1+\alpha},
\]
where $\IF(x;h_n,F)$ is a step function in $x$. The plug-in influence function is
\[
\IF(x;\tilde h_n,F)=\frac{\alpha h_n\log n}{(1+\alpha)^2}\,(\alpha\log x-1)\quad(x\ge1),
\qquad \mathrm{GES}(\tilde h_n)=\infty.
\]
\end{proposition}

Since one count contributes mass $1/n$ to the empirical distribution, replacing a count $X_i$ by the value $x$ moves a functional $T$ by approximately $\{\IF(x;T,F)-\IF(X_i;T,F)\}/n$, which for $H_n$ is below one in absolute value, consistent with the bound in Proposition~\ref{prop:stable}. For the plug-in estimator, by contrast, the effect grows logarithmically in $x$, approximately as $0.055\log x$ with $\alpha=1$ and $n=1000$. Even so, a single count of $10^9$ citations moves the plug-in estimator by only about one on average (Supplementary Figure~S3), and in this Pareto setting isolated recording errors of realistic size can be expected to affect both estimators comparably. %

If instead a fixed fraction $\varepsilon$ of the counts is contaminated, the effect can be approximated by $\varepsilon\,\IF(x;T,F)$, which for the plug-in estimator is unbounded in $x$. To bound this influence, we cap $\log X$ at a level $\tau$ in the Pareto estimating equation, which gives a winsorized plug-in estimator $\hat h_\tau$. Its efficiency, gross-error sensitivity and upper breakdown point can be found in Supplementary Section~S4 \citep[robust tail-index estimators based on trimming and on density power divergences are studied in][]{brazauskas2000,vandewalle2007,ghosh2017}. %

\section{Misspecification, tail extrapolation and pooling}\label{sec:misspec}

Contamination alters some of the counts, whereas misspecification of the working model, which is not covered by Theorem~\ref{thm:are}, alters the target of the fit. Paretian models (Lotka's law, in bibliometric usage) have been used in parametric work on the $h$-index \citep{glanzel2006,eggherousseau2006,beirlant2010}, although their fit to individual citation records has been questioned \citep{burrell2013}, and negative binomial models have also been used \citep{cerchiello2016}. Under misspecification and the regularity conditions of \citet{white1982}, the MLE converges to the pseudo-true value $\theta^*$ that minimizes the Kullback--Leibler divergence from the true distribution, and the plug-in estimator will then estimate $h_n(\theta^*)$ instead of $h_n$.

\begin{proposition}[Misspecified plug-in estimator]\label{prop:misspec}
Let the citation distribution satisfy $S(x)=C\,x^{-\alpha}\{1+o(1)\}$, so that $h_n=(Cn)^{1/(1+\alpha)}\{1+o(1)\}$. Let the working model satisfy $S_\theta(x)=C(\theta)x^{-\alpha(\theta)}\{1+o(1)\}$ uniformly on a neighborhood of $\theta^*$, with $C(\theta)>0$ continuous, and suppose that (R2) holds uniformly on that neighborhood and that $\hat\theta-\theta^*=\mathcal{O}_p(n^{-1/2})$. Let $C^*=C(\theta^*)$ and $\alpha^*=\alpha(\theta^*)$. Then
\[
\frac{\hat h_n}{h_n}=\{1+o_p(1)\}\,\frac{(C^*n)^{1/(1+\alpha^*)}}{(Cn)^{1/(1+\alpha)}}.
\]
If $\alpha^*=\alpha$ and $C^*\ne C$, then the ratio converges in probability to $(C^*/C)^{1/(1+\alpha)}\neq1$. If $\alpha^*\ne\alpha$, then it tends to $0$ or $\infty$ at the polynomial rate $n^{1/(1+\alpha^*)-1/(1+\alpha)}$. In both cases $|\hat h_n-h_n|/h_n^{1/2}\to\infty$ in probability, whereas $(H_n-h_n)/h_n^{1/2}=\mathcal{O}_p(1)$.
\end{proposition}

Under misspecification of the tail constant or of the tail index, the MSE of the plug-in estimator therefore exceeds the variance $\Var(H_n)\sim h_n/(1+\alpha)^2$ of (R1) by a factor $\Omega(h_n)$, since $\E(\hat h_n-h_n)^2\ge a^2h_n^2\,\Prob(|\hat h_n-h_n|\ge ah_n)$ for every $a>0$ and the proof of Proposition~\ref{prop:misspec} (Appendix~\ref{app:proofs}) gives an $a$ for which this probability tends to one. %

A working model that reproduced the tail constant and index exactly would leave only the second-order terms of the upper tail in the difference $h_n(\theta^*)-h_n$. Unfortunately, a parametric model ties the tail constant and the tail index to the fit in the body of the distribution, and hence a misfit in the body is enough to produce $C^*\neq C$ or $\alpha^*\ne\alpha$.

For example, the known-scale Pareto model of Section~\ref{sec:effcs} is supported on $x\ge1$ and must be fitted conditionally on $X\ge1$, with the number $m=\sum_i\ind\{X_i\ge1\}$ of cited papers in place of $n$. This plug-in estimator solves $m\hat S^-(h)/\hat S^-(1)=h$ given the fitted survival function $\hat S$ and is equal to
\[
m^{1/(1+\hat\alpha_+)},\qquad \hat\alpha_+^{-1}=m^{-1}\sum_{i:X_i\ge1}\log X_i.
\] For a Lomax distribution with $\alpha=\sigma=1$ we have $m/n\to1/2$ and $\E(\log X\mid X\ge1)=2\log2$. The pseudo-true values are then $C^*=1/2$ and $\alpha^*=1/(2\log2)\approx0.72$, against $C=\alpha=1$. Since $\alpha^*<\alpha$, the plug-in estimator overestimates $h_n$, and in our simulations from this Lomax distribution (Supplementary Table~S4) the MSE of this plug-in estimator is $4.9$ times that of $H_n$ when $n=1000$ and $69$ times when $n=10^4$. Conversely, a Pareto model on $x\ge1$ ties the tail constant to the proportion of cited papers, $C^*\le1$, whereas counts on a larger scale $\sigma$ have $C=\sigma^\alpha$ far above one. On short records this error in $C$ can make the plug-in estimator underestimate $h_n$, consistent with the underestimation that \citet{burrell2013} reported for $h$-index formulas derived under Lotka's law. %

\subsection{Hill--Weissman plug-in estimator}\label{sec:hw}
Here we follow extreme-value theory, fit the tail to the $k+1$ largest observations only, with $k/n\to0$ and $X_{(k+1)}>0$, and use the fitted tail index to extrapolate. The well-known Hill estimator \citep{hill1975} based on the order statistics $X_{(1)}\ge\dots\ge X_{(n)}$ is defined by
\[
\hat\gamma_k=\frac1k\sum_{i=1}^k\log X_{(i)}-\log X_{(k+1)},\qquad \hat\alpha_k=1/\hat\gamma_k.
\]
Weissman's simple tail extrapolation \citep{weissman1978} estimates the survival function above $X_{(k+1)}$ as $\hat S_k(x)=(k/n)(x/X_{(k+1)})^{-\hat\alpha_k}$, and solving $n\hat S_k(h)=h$ gives the Hill--Weissman plug-in estimator
\[
\hW=\bigl(k\,X_{(k+1)}^{\hat\alpha_k}\bigr)^{1/(1+\hat\alpha_k)}.
\]
Let the citation distribution be continuous with an eventually strictly decreasing survival function, and let $U(t)=F^{\leftarrow}(1-1/t)$ be its tail quantile function, so that $h_n=U(n/h_n)$ for large $n$.

\begin{assumption}[Second-order regular variation]\label{ass:sorv}
For some $\gamma=1/\alpha>0$, some $\rho<0$ and a function $A$ of constant sign near infinity with $A(tx)/A(t)\to x^{\rho}$ as $t\to\infty$ for every $x>0$,
\[
\lim_{t\to\infty}\frac{\log U(tx)-\log U(t)-\gamma\log x}{A(t)}=\frac{x^\rho-1}{\rho}\qquad(x>0).
\]
\end{assumption}

\begin{proposition}[Hill--Weissman plug-in estimator]\label{prop:semi}
Under Assumption~\ref{ass:sorv}, let $k=\lfloor\kappa h_n\rfloor$ for a fixed $\kappa>1$, and suppose that $\sqrt k\,A(n/k)\to0$. Then
\[
\sqrt k\left(\frac{\hW}{h_n}-1\right)\overset{\mathcal D}{\longrightarrow}N\Bigl(0,\frac{1+\log^2\kappa}{(1+\alpha)^2}\Bigr).
\]
If, in addition, $(H_n-h_n)/h_n^{1/2}=\mathcal{O}_p(1)$, then the same limit holds for the data-driven choice $k=\lfloor\kappa H_n\rfloor$. If, furthermore, $\Var(H_n)\sim h_n/(1+\alpha)^2$, then the ratio of the asymptotic variance of $\hW$ implied by this limit to $\Var(H_n)$ tends to $(1+\log^2\kappa)/\kappa$.
\end{proposition}

Here the limit combines two asymptotically independent errors, of $\log X_{(k+1)}$ and of the Hill estimator, each with asymptotic variance $\gamma^2/k$ \citep[Theorems~2.4.8 and~3.2.5 and Lemma~3.2.3]{dehaan2006}. Extrapolating from $X_{(k+1)}$ up to $h_n$ multiplies the second error by $\log(k/h_n)\to\log\kappa$ (Appendix~\ref{app:proofs}). The variance ratio $(1+\log^2\kappa)/\kappa$ equals one for $\kappa=1$, where there is no extrapolation, and in fact decreases in $\kappa$, since using $\kappa$ times as many order statistics divides the variance by $\kappa$ while extrapolation multiplies it only by $1+\log^2\kappa$. %

How far the tail can be extrapolated is limited by the condition $\sqrt k\,A(n/k)\to0$ of Proposition~\ref{prop:semi}, which removes the asymptotic bias from the limiting distribution of $\sqrt{k}(\hW/h_n-1)$. In Hall's class with an exact second-order term $Dx^{-\beta}$, this condition holds for $k=\lfloor\kappa h_n\rfloor$ if and only if $\beta>1/2$ \citep{hall1982}; the Lomax and Burr XII models have $\beta=1$ and $\beta=c_1$, respectively.

The choice $k=\mathrm{round}(\kappa h_n)$, based on the unknown $h_n$, reduces MSE relative to $H_n$ by $22$ to $36\%$ for $\kappa\in\{2,4,8\}$ in our simulations of records of $n=1000$ and $n=10^4$ papers from Lomax and Burr XII citation distributions, the latter having $\beta=0.3$, outside this condition, whereas for $\kappa=16$ the extrapolation bias dominates (Supplementary Table~S4). This reduction is markedly smaller than that of a correctly specified parametric plug-in estimator (Pareto rows of Supplementary Table~S4), but the Hill--Weissman construction is attractive because it can be computed without a model for the body of the distribution. %

\subsection{Pooling shapes across records}\label{sec:pool}

Hiring and promotion decisions often rest on short records, such as a record of $16$ papers with $H_n=7$, the medians in the habilitation data of Section~\ref{sec:asn}, on which the Hill--Weissman plug-in estimator with $k=\lfloor4H_n\rfloor$ cannot be computed. On such records the tail index is particularly difficult to estimate. %

\begin{remark}[Known tail index]\label{rem:knownalpha}
The factor $\log^2 n$ in Theorem~\ref{thm:are} arises from estimating $\alpha$. If $\alpha$ is known and only the tail constant $C$ is estimated at the $\sqrt n$ rate, then
\[
\nabla_\theta\log h_n=(1+\alpha)^{-1}\nabla_\theta\log C+\mathcal{O}(1)=\mathcal{O}(1),
\]
and under the corresponding variance and remainder conditions $\Var(\hat h_n)=\mathcal{O}(h_n^2/n)$ and
\[
\frac{\Var(\hat h_n)}{\Var(H_n)}=\mathcal{O}(h_n/n)=\mathcal{O}(n^{-\alpha/(1+\alpha)}).
\]
\end{remark}

Borrowing strength across units has long been useful for short records, as in empirical Bayes estimation \citep{efronmorris1973} and in regional frequency analysis in hydrology, where pooling across sites reduces the error of flood quantile estimates for short records and loses its advantage as heterogeneity or record length grows \citep{hoskingwallis1988,fillstedinger1998}. Similarly, \citet{daouia2024} give optimally weighted pooling of Hill and Weissman estimators across samples.

Following these precedents, let a \emph{group} be a set of units (scholars or applications) that are to be analyzed together, such as the applications of a single disciplinary sector and rank, associate or full professor, in the habilitation. The pooled plug-in estimator sets the shape parameters of a flexible model to values estimated from the records of the other units of the group, the \emph{donors}, and, given these shapes, fits only the scale parameter to the unit's own record. Instead of fixing the shapes, the partially pooled estimator, which can be seen as a simple form of hierarchical model, shrinks the record's own shape estimates toward those of the donors (Table~\ref{tbl:simdesign}; Supplementary Section~S6).

If the donor estimates are treated as fixed, the variance of the pooled estimator has no shape-estimation component, but when units differ in shape the fixed shape will introduce a bias of the kind in Proposition~\ref{prop:misspec}. %

\section{Simulation study}\label{sec:sim}

Neither Theorem~\ref{thm:are} nor Proposition~\ref{prop:misspec} can be used to determine for which record lengths the variance reduction outweighs the bias from misspecification, and the pooled plug-in estimators and the lognormal and negative binomial (NB2, variance quadratic in the mean) working models of Table~\ref{tbl:simdesign} lie outside these results. Hence we compare all the estimators by simulation. %

\subsection{Design}\label{sec:simdesign}

We simulate integer citation counts from the eight distributions of Table~\ref{tbl:simdesign}. Of these, two are \emph{benchmarks}, under which one working model is correctly specified, and every working model is misspecified for the other six. Each distribution is calibrated twice, in the \emph{$n=16$ calibration} and the \emph{$n=64$ calibration}, named for their calibration lengths. %

In the $n=16$ calibration each distribution has, for the median length $n=16$ of the habilitation records of Section~\ref{sec:asn}, $h_n/n=0.44$ and a ratio of $3.8$ between the interpolated $0.9$ and $0.5$ quantiles, the medians over these records of $H_n/n$ and of the same ratio of sample quantiles. The $n=64$ calibration, a useful sensitivity check, keeps this quantile ratio and has $h_n/n=0.20$ when $n=64$, whereas in both calibrations the highly cited mixture and the zero-inflated and slow-convergence distributions are calibrated to $h_n/n$ alone (Supplementary Section~S6). %

Here the estimand is the population index $h_n$ of each distribution, the root of $nS^-(h)=h$ as in Section~\ref{sec:setup}, and every plug-in estimator solves the same equation for its own fitted distribution. Continuous working models are fitted as discretized distributions, $X=\lfloor Y\rfloor$, by maximizing the likelihood of the interval probabilities $\Prob(k\le Y<k+1)$, conditionally on $X\ge1$, and each such plug-in estimator then solves $m\hat S^-(h)/\hat S^-(1)=h$ as in Section~\ref{sec:misspec}. When a fit fails or reaches a parameter bound, the plug-in estimator cannot be computed for that record and is replaced by $H_n$, except in one case of the Burr XII fit (see Supplementary Section~S6). %

To evaluate pooling when shapes differ across units, we group the simulated units into groups of $30$, each unit having its own parameters and record. The scale parameter varies across the units of a group with log-scale standard deviation $0.5$, and each shape parameter with log-scale standard deviation $\omega\in\{0.1,0.3\}$, the \emph{shape heterogeneity}. For a given unit, the estimand is the unit's own $h_n$, and the other $29$ units of the group serve as donors. %

Within a group all units have the same record length, and nine lengths are simulated: $n\in\{12,16,25,32,64,128,256,512,1024\}$. Each \emph{scenario}, a combination of distribution, calibration, $\omega$ and record length, has between $150$ and $600$ groups, and the Monte Carlo standard error of every MSE ratio between $0.8$ and $1.25$ is not above $0.048$ (see Supplementary Section~S6). %

\begin{table}[t]
\centering
\caption{Distributions of citation counts and estimators of the simulation study. Supplementary Section~S6 lists the parameters.}
\label{tbl:simdesign}
\small
\begin{tabular}{p{0.27\linewidth}p{0.67\linewidth}}
\toprule
distribution & description\\
\midrule
Burr XII benchmark & discretized Burr XII distribution with tail index $1.81$; the Burr XII model is correctly specified\\
NB2 benchmark & negative binomial (NB2) distribution, whose variance is quadratic in the mean and whose tail is geometric; the NB2 model is correctly specified\\
Poisson--lognormal & Poisson counts with lognormal means\\
highly cited & mixture in which $10\%$ of papers come from a component with tail index $1$\\
zero-inflated & Poisson--lognormal distribution with $30\%$ structural zeros\\
paper age & Poisson mean equal to a lognormal quality times $1-e^{-\mathrm{age}/4}$, for a paper age uniform on $\{1,\dots,15\}$\\
slow convergence & tail index $1.2$ and second-order exponent $\beta=0.3$, outside the condition $\beta>1/2$ of Section~\ref{sec:hw}\\
clustered papers & Poisson--lognormal distribution with research lines of five papers that share a random effect accounting for $30\%$ of the log-scale variance\\
\midrule
estimator & fit\\
\midrule
Pareto, lognormal, Burr XII & plug-in of the model fitted to the record\\
NB2 & plug-in of the NB2 model of \citet{cerchiello2016}, fitted to all counts\\
pooled lognormal, pooled Burr XII & shape parameters fixed at the median of the shape estimates that the other units of the group whose own fit is defined obtain from their own records; scale fitted to the record\\ %
partially pooled Burr XII & likelihood of the record plus a normal penalty on the log shape parameters, with mean and covariance estimated from the other units and the covariance corrected for their estimation error\\
Hill--Weissman & $\hW$ with $k=\lfloor4H_n\rfloor$\\
\bottomrule
\end{tabular}
\end{table}

\subsection{Mean squared error}\label{sec:simmse}

For records of up to $32$ papers, the lognormal, Burr XII and pooled lognormal plug-in estimators improve on $H_n$ in MSE for nearly every distribution, even though a working model is correctly specified only for the two benchmarks. Unless stated otherwise, the numbers in this subsection refer to the $n=16$ calibration with $\omega=0.3$, as shown in Figure~\ref{fig:sim}, and the other three combinations of calibration and $\omega$ lead to similar conclusions (see Supplementary Figure~S5). %

For these lengths, and under distributions that misspecify the plug-in estimator's own working model, the largest reduction in MSE is $36\%$ for the lognormal estimator, $18\%$ for the Burr XII estimator and $39\%$ for the pooled lognormal estimator. By contrast, the ratios $\MSE(T)/\MSE(H_n)$ of the Pareto plug-in estimator $T$ have median $1.78$ across the eight distributions when $n=16$ and are above one for nearly every record length, far more so for long records (median $345$ when $n=1024$), since a single parameter must be fitted to both the body and the tail. %

As records lengthen, the pooled estimators, which fix their shape parameters, and the NB2 estimator, which fixes a geometric tail, exceed $H_n$ in MSE under misspecification. The \emph{crossover length} of a plug-in estimator is defined to be the record length where the ratio first rises above one (see Table~\ref{tbl:simcross}). For both pooled estimators and every distribution, the crossover lengths are larger under the smaller shape heterogeneity $\omega=0.1$, and the ratios generally cross one at smaller $n$ when record lengths vary within a group (see Supplementary Section~S6). For $n=1024$ with $\omega=0.3$, the median ratios across distributions are about $20$ for the pooled lognormal estimator and $16$ for the pooled Burr XII estimator. %

Under the NB2 benchmark the NB2 estimator has the smallest ratio of all estimators from $n=25$ on. Its geometric tail, however, fits the heavier tails of the other distributions very poorly, with a ratio above $100$ for $n=1024$ under three of them. %

The ratios of the lognormal estimator are between $0.62$ and $0.81$ for every record length under four of the six distributions that misspecify every working model. %

In fact, the Burr XII estimator, which estimates the shape from the record, has point-estimate ratios below one for all eight distributions and every $n\le512$, with median $0.76$ when $n=256$. For $n\le32$, however, the Burr XII fit can be computed for a median, across scenarios, of only $43\%$ of records, and on the other records the plug-in estimator is taken to be $H_n$. Its ratio is markedly lower on the records where it can be computed, with median $0.74$ as against $0.89$ over all records. The partially pooled Burr XII estimator has ratios between $0.87$ and $1.10$ for $n\le32$, and for $n\ge64$ the ratio is below one under every distribution except the highly cited mixture. %

Finally, the Hill--Weissman plug-in estimator is poorly suited to short records, since it needs more than $4H_n$ cited papers and can be computed for a median of about $2\%$ of records with $n\le32$ (see Supplementary Section~S6). Over all record lengths, the reduction in MSE relative to $H_n$ is no more than $24\%$ (Figure~\ref{fig:sim}). %

\begin{figure}[t]
\centering
\includegraphics[width=\linewidth]{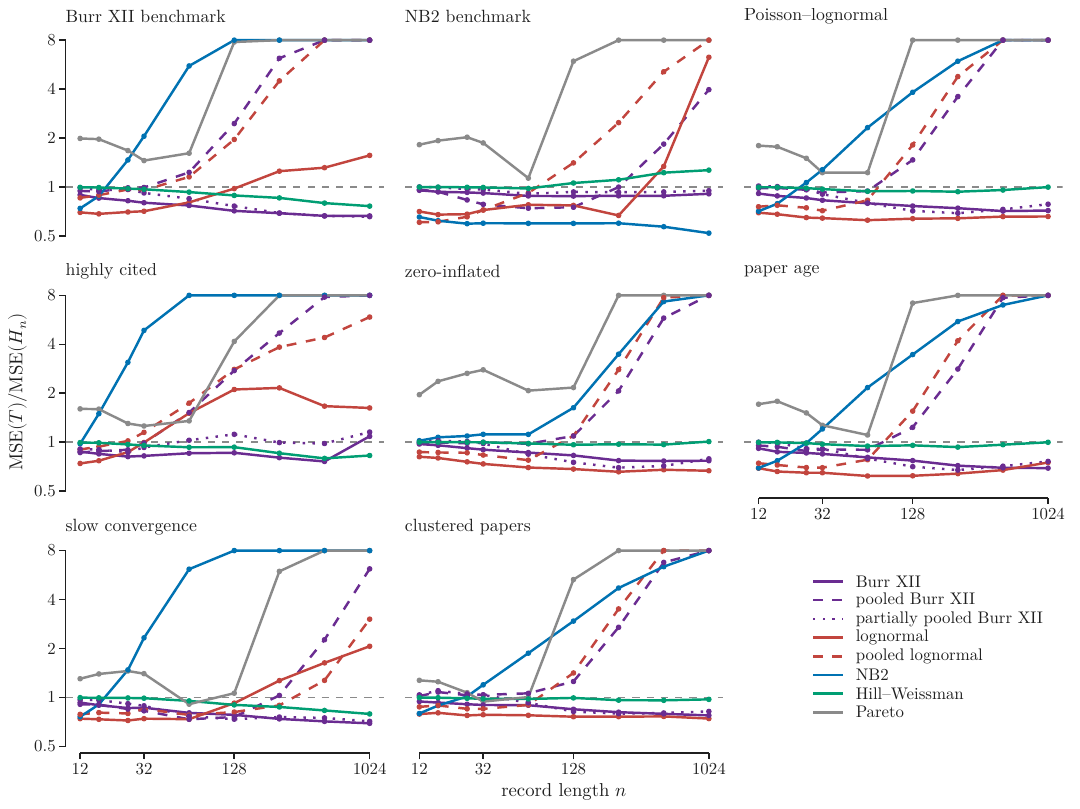}
\caption{Ratio $\MSE(T)/\MSE(H_n)$ for each estimator $T$ of Table~\ref{tbl:simdesign}, by record length, under the eight distributions of citation counts, in the $n=16$ calibration with $\omega=0.3$, from $150$--$600$ groups of $30$ records per point. Values above $8$ are drawn at $8$.}
\label{fig:sim}
\end{figure}

\begin{table}[t]
\centering
\caption{Crossover lengths, the record lengths $n$ at which $\MSE(T)/\MSE(H_n)$ first rises above one ($n=16$ calibration, point estimates, $\log\{\MSE(T)/\MSE(H_n)\}$ interpolated linearly in $\log n$). Dash: below one at every record length; asterisk: at least one at every record length. The unpooled lognormal and NB2 estimators are shown for $\omega=0.3$ only (Supplementary Figure~S5 covers $\omega=0.1$). PLN: Poisson--lognormal; other columns as in Table~\ref{tbl:simdesign}.}
\label{tbl:simcross}
\small
\begin{tabular}{llrrrrrrrr}
\toprule
& & \multicolumn{2}{c}{benchmarks} & \multicolumn{6}{c}{every working model misspecified}\\
\cmidrule(lr){3-4}\cmidrule(lr){5-10}
estimator & $\omega$ & Burr XII & NB2 & PLN & highly cited & zero-infl. & age & slow conv. & clustered\\
\midrule
pooled lognormal & 0.3 & 38 & 73 & 76 & 23 & 107 & 82 & 319 & 75\\
 & 0.1 & 194 & 94 & 234 & 34 & 307 & 259 & -- & 276\\
pooled Burr XII & 0.3 & 33 & 257 & 70 & 33 & 74 & 81 & 240 & $*$\\
 & 0.1 & 187 & -- & 257 & 422 & 328 & 297 & -- & 286\\
lognormal & 0.3 & 137 & 383 & -- & 32 & -- & -- & 153 & --\\
NB2 & 0.3 & 18 & -- & 23 & 12 & $*$ & 25 & 18 & 24\\
\bottomrule
\end{tabular}
\end{table}

\subsection{Threshold decisions}\label{sec:simdec}

We also compare the \emph{threshold rule} $\ind\{T\ge t\}$ of each plug-in estimator $T$ with the empirical threshold rule $\ind\{H_n\ge t\}$, both of which estimate the population decision $\ind\{h_n\ge t\}$ of Section~\ref{sec:setup} for a given integer threshold $t$. For each record, we take as thresholds the positive integers within $2$ of $\lfloor h_n\rfloor$. We let the \emph{error rate} of a rule be the proportion of \emph{record--threshold pairs}, pooled over scenarios with their realized numbers of groups, for which it differs from $\ind\{h_n\ge t\}$. In Table~\ref{tbl:simdec} we give, by the \emph{observed margin} $H_n-t$, the error rates of the empirical threshold rule and of five model-based rules (lognormal, NB2, pooled lognormal, pooled Burr XII and partially pooled Burr XII) for records of up to $32$ papers in the $n=16$ calibration, aggregated over distributions, both values of $\omega$ and record lengths. The Burr XII and Hill--Weissman rules are omitted because they can be computed for under half of these records, and the Pareto rule because its MSE generally exceeds that of $H_n$ (Section~\ref{sec:simmse}). %

When the empirical index equals the threshold, $h_n$ is below the threshold for $40\%$ of the record--threshold pairs, all of which the empirical threshold rule passes. The pooled lognormal rule and the pooled and partially pooled Burr XII rules err in only $31.5$ to $36.7\%$ of them. When the empirical threshold rule and one of the five model-based rules disagree on records with $H_n=t$, the model-based rule is right $55$ to $63\%$ of the time. %

For the pooled and partially pooled Burr XII rules, this reduction holds for each distribution, record length and value of $\omega$ separately except the clustered-paper distribution, for which it lies between $-1$ and $2$ percentage points. This reduction, however, varies in size with the distribution of $h_n-t$ over the record--threshold pairs, and hence in part on our choice of thresholds within $2$ of $\lfloor h_n\rfloor$. Away from this margin, for $H_n-t=\pm1$, the aggregated error rates of the model-based rules other than NB2 differ from that of the empirical threshold rule by $2.0$ percentage points or less, although the pooled and partially pooled Burr XII rules err slightly more often at $H_n=t+1$ ($0.179$ and $0.178$, against $0.172$). In addition, every model-based rule except NB2 improves on the empirical threshold rule over all record--threshold pairs for which $|H_n-t|\le2$, as Table~\ref{tbl:simdec} shows, and weighting every scenario equally changes these rates by at most $0.003$, and those of the NB2 rule by at most $0.009$. %

\begin{table}[t]
\centering
\caption{Error rates of the threshold rules for records of at most $32$ papers ($n=16$ calibration, all distributions, both values of $\omega$), by the observed margin $H_n-t$; all: $|H_n-t|\le2$.}
\label{tbl:simdec}
\small
\setlength{\tabcolsep}{5.5pt}
\begin{tabular}{rrrrrrr}
\toprule
$H_n-t$ & $H_n$ & lognormal & NB2 & pooled lognormal & pooled Burr XII & partially pooled\\
\midrule
$-1$ & 0.321 & 0.302 & 0.360 & 0.308 & 0.313 & 0.315\\
$0$  & 0.397 & 0.318 & 0.342 & 0.315 & 0.350 & 0.367\\
$+1$ & 0.172 & 0.162 & 0.176 & 0.162 & 0.179 & 0.178\\
all & 0.190 & 0.171 & 0.201 & 0.172 & 0.182 & 0.185\\
\bottomrule
\end{tabular}
\end{table}

\section{Application: the Italian \emph{Abilitazione Scientifica Nazionale}}\label{sec:asn}

\subsection{Data and estimand}

Candidates in the 2016--2018 round of the ASN apply for one of two ranks, associate or full professor, in a disciplinary sector. In the sectors assessed by bibliometric indicators, an application was required to meet at least two of three thresholds set for its sector and rank, one of them on the $h$-index of the listed publications, as a necessary condition for the qualification \citep[][Annex~C and Art.~6]{dm120_2016}. We refer to whether an application meets this condition as its \emph{bibliometric eligibility}, and the $h$-index decides it whenever exactly one of the other two thresholds is met.

Public deposits of this round contain, for every application in the bibliometric sectors, the official indicators, the thresholds, the qualification outcome and the DOIs of the works in the candidate's curriculum \citep{bologna2021data}. We study the close calls, the $4603$ applications in which the $h$-index decides bibliometric eligibility, the official $h$-index is within two of its threshold and the window of the $h$-index indicator contains one or more listed works. %

For each application we reconstruct the record from OpenAlex \citep{priem2022openalex} as the works listed by DOI and published in the $10$-year (associate) or $15$-year (full professorship) window of the $h$-index indicator. Citation counts are reconstructed to the application deadline, and the citations of the deadline year are prorated. The estimand is the population index $h_n$ of the distribution that generates the citation counts in this record. It is not the official index, computed from Scopus and Web of Science, and the empirical index $H_n$ of the OpenAlex record and the official index agree on whether a candidate meets the threshold in only $63\%$ of the applications. These records have medians of $16$ papers, $H_n=7$ and $H_n/n=0.44$. Since qualification was decided by committees that judged more than the thresholds, the outcome cannot be used as a check on any estimator, and we study only the $h$-threshold decision $\ind\{T\ge t\}$ for each estimator $T$ and the $h$-index threshold $t$ of the application's sector and rank. %

We apply $H_n$ and all estimators of Section~\ref{sec:sim} except the Pareto and Hill--Weissman plug-in estimators, both poorly suited to records of these lengths (Section~\ref{sec:simmse}). Donors for the pooled and partially pooled plug-in estimators are taken as the other applications of the same sector and rank, or of the same scientific area and rank when the sector provides fewer than $20$ donors, excluding applications of the same person, identified by overlapping lists of DOIs. The $95\%$ percentile intervals of Table~\ref{tbl:asn} are obtained from $2000$ bootstrap resamples of the $3605$ persons with the fitted plug-in estimates held fixed, and so do not account for the variability of the donors' shapes. %

\subsection{Results}

In comparison to $H_n$, the lognormal, NB2, pooled and partially pooled estimators change between $13.0$ and $16.9\%$ of the $h$-threshold decisions (Table~\ref{tbl:asn}), whereas the Burr XII plug-in estimator, computable for only $24\%$ of these records, changes $2.5\%$. Most changes turn a pass into a fail. For the pooled Burr XII estimator, $12.3\%$ of the decisions move from pass to fail ($95\%$ interval $11.3$--$13.4\%$), far more than the $2.3\%$ that move from fail to pass ($1.8$--$2.7\%$). The direction of the changes is not affected by how the deadline-year citations are counted (Supplementary Table~S6). %

The changes are strongly concentrated on the margins $H_n=t$ and $H_n=t-1$, where noise alone would also produce them. Of the $568$ moves to fail of the pooled Burr XII estimator, $476$ concern the $1128$ applications with $H_n=t$, and $95$ of its $104$ moves to pass have $H_n=t-1$. Since the empirical threshold rule passes every application with $H_n=t$, replacing $H_n$ by $H_n+U$, with $U$ uniform on $(-1/2,1/2)$ and independent of the record, would move half of these applications to fail in expectation, or $12.3\%$ of all decisions, the same share that the pooled Burr XII estimator moves from pass to fail. Indeed, resampling the $n$ papers of each record with replacement and recomputing $H_n$ ($500$ resamples) reverses the empirical decision with a frequency that averages $31\%$ over the applications with $H_n=t$ and $32\%$ over those with $H_n=t-1$. As a simple check, each estimate can be rounded to the nearest integer before it is compared with $t$, and the estimators other than Burr XII then change $10.4$ to $11.8\%$ of the decisions, $3.6$ to $6.5\%$ from pass to fail and $4.0$ to $6.8\%$ from fail to pass. %

However, the plug-in changes differ from such noise in which applications they select. Among the applications where $H_n=t$, the median ratio of the largest count to $t$ is $4.2$ for those that the pooled Burr XII estimator moves to fail and $5.9$ for those it keeps. The pooled lognormal estimator, which fits a different working model, also moves to fail $91\%$ of the applications with $H_n=t$ that the pooled Burr XII estimator moves to fail. These two plug-in estimators thus tend to move to fail the candidates for whom the papers with $X_i\ge t$ are less cited, whereas the decision $\ind\{H_n\ge t\}$ depends only on the number of such papers. Unfortunately, these moves cannot be checked against $h_n$. %
\begin{table}[t]
\centering
\caption{Changes in the $h$-threshold decision $\ind\{T\ge t\}$ relative to $\ind\{H_n\ge t\}$ for $4603$ ASN applications in which the $h$-index decides bibliometric eligibility and the official index is within two of its threshold, with $95\%$ percentile intervals from $2000$ bootstrap resamples of persons, conditional on the fitted estimates and the donors' shapes. Defined: proportion of records for which the estimator can be computed (elsewhere it is replaced by $H_n$).}
\label{tbl:asn}
\small
\begin{tabular}{lrrrr}
\toprule
estimator & defined & pass to fail (\%) & fail to pass (\%) & changed (\%)\\
\midrule
lognormal & 0.97 & 15.8 [14.6, 16.9] & 1.1 [0.8, 1.4] & 16.9\\
Burr XII & 0.24 & 2.2 [1.7, 2.7] & 0.4 [0.2, 0.6] & 2.5\\
NB2 & 0.97 & 13.5 [12.4, 14.6] & 2.7 [2.2, 3.2] & 16.3\\
pooled lognormal & 0.99 & 15.3 [14.2, 16.5] & 1.6 [1.2, 2.0] & 16.9\\
pooled Burr XII & 0.99 & 12.3 [11.3, 13.4] & 2.3 [1.8, 2.7] & 14.6\\
partially pooled Burr XII & 0.96 & 10.2 [9.2, 11.2] & 2.8 [2.3, 3.3] & 13.0\\
\bottomrule
\end{tabular}
\end{table}

\section{Discussion}\label{sec:disc}

In this paper we have treated the $h$-index, which hiring and promotion reviews apply as a measurement \citep{hicks2015}, as the empirical plug-in estimator $H_n$ of a population index $h_n$. This view is useful because it allows us to distinguish the MSE of an estimator of $h_n$ from the misclassification probability of a threshold rule.

For estimating $h_n$, we show that the MLE plug-in estimator under a correctly specified model in Hall's class attains the H\'ajek--Le Cam bound, and its variance relative to that of $H_n$ tends to zero. However, a misspecified tail constant or tail index gives the plug-in estimator an error of larger order than that of $H_n$. As records lengthen, the misspecification error, of order at least $h_n$ (Proposition~\ref{prop:misspec}), therefore eventually dominates. In our simulations, however, the variance reduction generally outweighs this bias for the record lengths of hiring and promotion reviews. %

For records of up to $32$ papers, in the $n=16$ calibration with $\omega=0.3$, the lognormal, Burr XII and pooled lognormal plug-in estimators have MSE up to $36$, $18$ and $39\%$ below that of $H_n$ under distributions for which their working models are misspecified. The Burr XII estimator, which estimates the shape from the record and is replaced by $H_n$ where the fit fails, has an estimated MSE below that of $H_n$ for all eight simulated distributions up to records of $512$ papers. This improvement generally holds for the pooled estimators up to a crossover length that grows as the shape heterogeneity across units falls (see Table~\ref{tbl:simcross}), whereas the misspecified NB2 estimator, which assumes a geometric tail, exceeds $H_n$ in MSE on all but the shortest records. %

For threshold decisions, the empirical threshold rule passes a scholar whose population index equals the threshold about half the time (Section~\ref{sec:setup}), and greater efficiency alone does not remove this uncertainty. Records with $H_n=t$, however, mix scholars with population indices on either side of the threshold, and on such records the plug-in rules err less often than the empirical threshold rule in our simulations. Perhaps more important for practice, the record from which the index is computed changes more decisions than the choice of estimator. The official index and the index of the reconstructed OpenAlex record disagree on whether a candidate meets the threshold in $37\%$ of these applications, over twice as often as any of the plug-in estimators changes a decision. Because the estimand is defined on the OpenAlex record, the analysis cannot be taken to show that the official decisions were wrong. %

A rule that took the uncertainty of $H_n$ into account, as the Leiden Manifesto for research metrics asks \citep{hicks2015}, would pass a scholar only when the data support $h_n\ge t$. Since $H_n\ge t$ exactly when the proportion $N_n(t)/n$ of papers cited at least $t$ times is at least $t/n$, and $h_n\ge t$ exactly when $S^-(t)\ge t/n$, the threshold decision can be reduced to a statement about the binomial proportion $S^-(t)$. An exact one-sided lower binomial confidence bound for $S^-(t)$ gives a simple rule of this kind, which passes a scholar only when the bound exceeds $t/n$ and thereby bounds the probability of passing a scholar with population index below $t$ by one minus the confidence level of the bound. Conversely, the same rule fails a scholar when the upper bound falls below $t/n$, and otherwise it leaves the decision undecided. On records as short as those of the habilitation data, however, this rule leaves more than nine out of every ten applications with $H_n$ within one of $t$ undecided (Supplementary Section~S7). %

\section*{Data and code availability}

\noindent\textbf{Data availability.} The habilitation analysis combines the anonymized ASN deposit of \citet{bologna2021data} and the tables of \url{https://github.com/sosgang/coverage_asn} with OpenAlex citation data retrieved in September 2026 \citep{priem2022openalex}. The linked records contain personal data and are not redistributed; the scripts that rebuild them, and all simulation, fitting and figure scripts, are available at \url{https://github.com/tomchen00/h-index-efficiency}.

\noindent\textbf{Reproducibility.} The simulation study uses L'Ecuyer streams with a fixed master seed, one stream per scenario and group, and the other simulations use a fixed seed; the habilitation analysis caches the OpenAlex responses and recomputes all downstream quantities, and its bootstrap uses a fixed seed.

\section*{Declarations}

\noindent\textbf{Funding.} This research did not receive any specific grant from funding agencies in the
public, commercial, or not-for-profit sectors.

\noindent\textbf{Competing interests.} The author declares that he has no known competing financial
interests or personal relationships that could have appeared to influence the work reported in this paper.

\noindent\textbf{Use of generative AI.} During the preparation of this work the author used Anthropic's
Claude (via Claude Code) to draft and edit prose and to write and debug the analysis code (simulation, tail
fitting, bootstrap, data linkage and figures). After using this tool, the author reviewed and edited all
content as needed and takes full responsibility for the content of the article.

\appendix

\section{Proofs}\label{app:proofs}

\begin{proof}[Proof of Theorem~\ref{thm:are}]
(i) By (R2),
$\nabla_\theta\log h_n=-\{\log n/(1+\alpha)^2\}\nabla_\theta\alpha+\mathcal{O}(1)$,
and (R3)--(R4) give
\[
\Var(\hat h_n)\sim\frac{h_n^2\log^2 n}{(1+\alpha)^4n}\,v_\alpha .
\]
Dividing by $\Var(H_n)\sim h_n/(1+\alpha)^2$ from (R1) and using
$h_n/n\sim C^{1/(1+\alpha)}n^{-\alpha/(1+\alpha)}$
from~\eqref{eq:hn} yields~\eqref{eq:Ktheta}. By (R3), $K_\theta>0$. In the Pareto model, $n\Var(\hat\alpha)\to\alpha^2$ because $\log X\sim\mathrm{Exp}(\alpha)$, and $h_n(\alpha)=\exp\{\log n/(1+\alpha)\}$ has
$\frac{d}{d\alpha}h_n=-\{\log n/(1+\alpha)^2\}h_n$; the last equality in the display uses $\log h_n=\log n/(1+\alpha)$. Finally, (R4) gives $\MSE(\hat h_n)\sim\Var(\hat h_n)$.

(ii) Write $h_n=h_n(\theta)$, $r_n=\sqrt n/(h_n\log n)$ and
$\sigma^2=a^\top I(\theta)^{-1}a=v_\alpha/(1+\alpha)^4$. For every regular $T_n$, set
$U_n=a^\top\theta+(T_n-h_n)/(h_n\log n)$. The assumed local expansion makes $U_n$ regular at $\theta$
for the fixed linear parameter $\vartheta\mapsto a^\top\vartheta$, so the convolution theorem
\citep[Theorem~8.8]{vandervaart1998} gives $Z_n=r_n(T_n-h_n)\Rightarrow Z$, where the law of $Z$ is the
convolution of $N(0,\sigma^2)$ with another distribution. For independent copies $Z_n'$ and $Z'$,
$(Z_n,Z_n')\Rightarrow(Z,Z')$, and the portmanteau theorem gives
\[
\liminf_{n\to\infty}\Var(Z_n)=\tfrac12\liminf_{n\to\infty}\E(Z_n-Z_n')^2\ge\tfrac12\E(Z-Z')^2=\Var(Z)\ge\sigma^2,
\]
with the variance read as $+\infty$ when the second moment is infinite. Asymptotic linearity of $\hat\theta$, (R4),
contiguity and the local expansion make $\hat h_n$ regular, and part~(i) gives its normalized variance limit $\sigma^2$.
\end{proof}

\begin{proof}[Proof of Proposition~\ref{prop:stable}]
The exceedance count $N_n(u)$ is nonincreasing in $u$ and changes by at most one at every level when a single observation changes. Let $R=R_{b,n}$, and let $R'$ and $N_n'$ denote the index and exceedance count of the modified record. Since $N_n(b(R+1))<R+1$ and $N'_n$ is nonincreasing, every $k\ge R+2$ satisfies
\[
N'_n(bk)\le N'_n(b(R+1))\le N_n(b(R+1))+1\le R+1<k.
\]
Hence $R'\le R+1$. Interchanging the two records gives $R\le R'+1$, so $|R'-R|\le1$.
\end{proof}

\begin{proof}[Proof of Proposition~\ref{prop:if}]
Differentiate the contaminated crossing equation
$nS_{(1-\varepsilon)F+\varepsilon\delta_x}(h)=h$
at $\varepsilon=0$. Since $nS'(h_n)=-\alpha$, the derivative of the left side in $h$ minus that of the right side is $-(1+\alpha)$, which gives the influence function of $h_n$; it integrates to zero under $F$. For the plug-in estimator, the mean functional $\nu(F)=\E_F\log X$ has influence function $\log x-1/\alpha$, so the tail index $\alpha=1/\nu$ has
$\IF(x;\alpha,F)=\alpha(1-\alpha\log x)$,
and the chain rule through $h_n(\alpha)$ gives the stated formula.
\end{proof}

\begin{proof}[Proof of Proposition~\ref{prop:misspec}]
By (R2),
\[
|\log h_n(\hat\theta)-\log h_n(\theta^*)|=\mathcal{O}(\log n)\,|\hat\theta-\theta^*|=\mathcal{O}_p(n^{-1/2}\log n)=o_p(1).
\]
The growth rate~\eqref{eq:hn} for the working model gives $h_n(\theta^*)=(C^*n)^{1/(1+\alpha^*)}\{1+o(1)\}$, which proves the display, and the two cases follow. In both, $|\hat h_n-h_n|\ge a\,h_n$ with probability tending to one for some $a>0$, and $h_n/h_n^{1/2}\to\infty$. For integer levels $k_\pm=h_n\pm Mh_n^{1/2}+\mathcal{O}(1)$, monotonicity of $S^-$ gives $\E N_n(k_+)\le h_n\le\E N_n(k_-)$, and Chebyshev's inequality bounds $\Prob(H_n\ge k_+)$ and $\Prob(H_n<k_-)$ by $\mathcal{O}(M^{-2})$, which proves the tightness of $(H_n-h_n)/h_n^{1/2}$.
\end{proof}

\begin{proof}[Proof of Proposition~\ref{prop:semi}]
Taking logarithms in the definitions of $\hW$ and $h_n=U(n/h_n)$ gives
\[
(1+\hat\gamma_k)\log\hW=\log X_{(k+1)}+\hat\gamma_k\log k,\qquad
(1+\gamma)\log h_n=\log U(n/k)+\gamma\log k+R_n,
\]
where $R_n=\log U(n/h_n)-\log U(n/k)-\gamma\log(k/h_n)$. Subtracting, with $\Delta_n=\log\hW-\log h_n$,
\[
(1+\hat\gamma_k)\Delta_n=\{\log X_{(k+1)}-\log U(n/k)\}+(\hat\gamma_k-\gamma)\log(k/h_n)-R_n .
\]
Since $k\to\infty$ and $k/n\to0$, the tail empirical process gives joint convergence of $\sqrt k\{\log X_{(k+1)}-\log U(n/k)\}$ and $\sqrt k(\hat\gamma_k-\gamma)$ to independent $N(0,\gamma^2)$ limits \citep[Theorems~2.4.8 and~3.2.5 and Lemma~3.2.3]{dehaan2006}, and $\log(k/h_n)\to\log\kappa$. Assumption~\ref{ass:sorv}, which holds locally uniformly in $x$, applied with $t=n/k$ and $x=k/h_n\to\kappa$, gives $R_n=A(n/k)(\kappa^\rho-1)/\rho+o\{A(n/k)\}=o(k^{-1/2})$. Hence $\sqrt k(1+\hat\gamma_k)\Delta_n$ converges to $N\{0,\gamma^2(1+\log^2\kappa)\}$, and since $\hat\gamma_k\to\gamma$ in probability, $\sqrt k\,\Delta_n$ converges to $N\{0,\gamma^2(1+\log^2\kappa)/(1+\gamma)^2\}=N\{0,(1+\log^2\kappa)/(1+\alpha)^2\}$. Since $\Delta_n\to0$ in probability, $\hW/h_n-1=\Delta_n\{1+o_p(1)\}$. With $k\sim\kappa h_n$, the asymptotic variance of $\hW$ implied by this limit is therefore $h_n^2(1+\log^2\kappa)/\{(1+\alpha)^2k\}\sim h_n(1+\log^2\kappa)/\{(1+\alpha)^2\kappa\}$, and dividing by $\Var(H_n)\sim h_n/(1+\alpha)^2$ gives the ratio $(1+\log^2\kappa)/\kappa$. For $k=\lfloor\kappa H_n\rfloor$, Supplementary Lemma~S1 shows that $\sqrt k\{\log\hat h^{\mathrm W}_{\lfloor\kappa H_n\rfloor}-\log\hat h^{\mathrm W}_{\lfloor\kappa h_n\rfloor}\}\to0$ in probability.
\end{proof}

\bibliographystyle{plainnat}
\bibliography{references}

\end{document}


\begin{center}
{\large\bfseries Supplementary Material for\\[0.4ex]
``The $h$-index as an estimator: efficiency, robustness and threshold decisions''}\\[0.8ex]
{\normalsize Tom Chen}\\[1.2ex]
\end{center}

\medskip
\noindent
Note that sections, results, equations, tables and figures numbered without the prefix S refer to the main paper. Sections~S1 and~S2 compare the data reductions underlying the model plug-in estimator and the empirical index. Section~S3 treats the parametric examples of Section~3, including the zeta and geometric distributions, Section~S4 the winsorized plug-in estimator, and Section~S5 the data-driven choice of $k$ in Proposition~4 and the simulations of the Hill--Weissman plug-in estimator. Further details of the simulation study and of the habilitation analysis can be found in Sections~S6 and~S7. Throughout, the empirical $h$-index of a citation record $\mathbf{x}=(x_1,\dots,x_n)$ is defined as follows:
\[
H(\mathbf{x})=\max\{k\in\mathbb{N}_0:\#\{i:x_i\ge k\}\ge k\},
\]
so that $H_n=H(X_1,\dots,X_n)$. The population quantity $r_n(\theta)$ is taken to be the root of $nS_\theta(br)=r$ for the
index $R_{b,n}$ of Remark~1, and for the $h$-index $b=1$ and $r_n=h_n$.

\section{Sufficient statistics for the model plug-in estimator}\label{supp:suff}

\begin{proposition}[Sufficient statistics and the model plug-in estimator]\label{prop:suff}
Let the citation distribution belong to a minimal $d$-parameter exponential family $p_\theta(x)=\exp\{\theta^\top T(x)-A(\theta)\}b(x)$, and suppose that the maximum-likelihood estimator (MLE) is unique and interior with probability tending to one. On this event, the model plug-in estimator $r_n(\hat\theta)$ is a deterministic function of $(n,\sum_i T(X_i))$. For geometric citation counts ($T(x)=x$), the plug-in $h$-index is a function of $n$ and $\sum_i X_i$; for Pareto and zeta citation counts ($T(x)=\log x$), it is a function of $n$ and $\sum_i\log X_i$.
\end{proposition}

\begin{proof}
The parameter-dependent part of the log-likelihood depends on the data only through $\sum_i T(X_i)$. The interior MLE solves $\nabla A(\hat\theta)=\Pn T$, so uniqueness makes it a function of $(n,\sum_i T(X_i))$, and composing with $r_n(\theta)$ gives the result. This is Fisher--Neyman sufficiency; completeness is not required.
\end{proof}

\citet{bertoli2017} and \citet{gagolewski2022} have proposed formulas based on summaries that have been chosen so that an index can be reconstructed. In Proposition~\ref{prop:suff}, by contrast, the sampling model itself determines the summary and its dimension. %

\section{Reduction of the empirical index to additive summaries}\label{supp:imposs}

A family of summaries $\phi_1,\dots,\phi_J$ is called \emph{nondegenerate} if each $\phi_j$ is continuously differentiable on $[0,\infty)$ and the derivatives $\phi_1',\dots,\phi_J'$ are linearly independent on that domain.

\begin{theorem}[Impossibility of model-free reduction]\label{thm:imposs}
Let $J$ be fixed as $n\to\infty$. (i)~If $\phi_1,\dots,\phi_J$ are nondegenerate, then for real-valued citation records and all sufficiently large $n$ there exist $\mathbf{x},\mathbf{x}'$ with $\sum_i\phi_j(x_i)=\sum_i\phi_j(x'_i)$ for every $j$ but $H(\mathbf{x})\ne H(\mathbf{x}')$. (ii)~For integer-valued records, the same conclusion holds for the power sums $\phi_j(x)=x^j$, $j=1,\dots,J$. Hence no fixed finite collection of additive summaries of the forms in (i) and (ii) determines the empirical index on all records.
\end{theorem}

\subsection{Proof of part (ii): an explicit integer construction}

For power sums, integer-valued records can be obtained by a simple finite-difference construction. The signed multiplicities $(-1)^k\binom{J+1}{k}$ are assigned to the integers $p,\dots,p+J+1$. The $(J+1)$th finite difference annihilates polynomials of degree at most $J$, and the multiset $\mathbf{x}_A$ formed by the even-$k$ terms and the multiset $\mathbf{x}_B$ formed by the odd-$k$ terms therefore each contain $2^J$ papers and have equal power sums $\sum X^j$, $j=0,\dots,J$. Their exceedance counts differ by one for the level $p+J+1$ and agree above it. Appending $G=p+J$ background papers with sufficiently large counts gives $\{H(\mathbf{x}_A),H(\mathbf{x}_B)\}=\{p+J+1,p+J\}$, and the construction can be extended to every larger record length by adding zero-count papers.

For example, take $J=3$ and $p=100$. The multisets $\mathbf{x}_A=\{100^{(1)},102^{(6)},104^{(1)}\}$ and $\mathbf{x}_B=\{101^{(4)},103^{(4)}\}$, with multiplicities as superscripts and each augmented by $G=103$ papers with $10^4$ citations, give records of size $n=111$. These records have identical $(\sum1,\sum X,\sum X^2,\sum X^3)$, but $H_A=104$ and $H_B=103$.

\subsection{Proof of part (i): nondegenerate summaries on real-valued records}

Let nondegenerate $\phi_1,\dots,\phi_J$ be fixed, together with a large integer $h$. We build a one-parameter family of real-valued records such that all $J$ summaries stay constant along it while $H$ jumps from $h$ to $h+1$.

Consider a record of $n=h+1+J$ papers, to be divided into three kinds: $h$ \emph{background} papers with a common large count $M>h+1$, one \emph{switching} paper with count $u$ near $h+1$, and $J$ \emph{balancing} papers with counts $v=(v_1,\dots,v_J)$ near a base point $v^0$ specified below, with all $v_i^0<h+1$. The background papers give $h$ papers with at least $h$ citations, which ensures $H\ge h$, and since the balancing papers have fewer than $h+1$ citations, they do not reach level $h+1$. Then $H=h$ when $u<h+1$ and $H=h+1$ when $u\ge h+1$. %

Let $\Psi:(0,\infty)^{1+J}\to\R^J$ be defined by $\Psi_j(u,v)=\phi_j(u)+\sum_{i=1}^J\phi_j(v_i)+h\,\phi_j(M)$, where the background term is constant. Its Jacobian with respect to $v$ is the $J\times J$ matrix $\mathcal{J}=[\phi_j'(v_i)]$. Because the $\phi_j'$ are continuous and linearly independent on $[0,\infty)$, they are linearly independent on $(0,\infty)$, and the vectors $(\phi_1'(v),\dots,\phi_J'(v))$, $v>0$, therefore span $\R^J$; a nonzero $c$ orthogonal to all of them would give $\sum_jc_j\phi_j'\equiv0$ on $(0,\infty)$. Choosing $J$ of these vectors that form a basis gives distinct points $v_1^0,\dots,v_J^0\in(0,\infty)$ with $\det[\phi_j'(v_i^0)]\ne0$. Fix such a base point $v^0$. Since $v^0$ does not depend on $h$, the requirement $v_i^0<h+1$ can be met by taking $h$ large. By the implicit function theorem there exist $\delta>0$ and a continuously differentiable map $u\mapsto v(u)$ on $(h+1-\delta,h+1+\delta)$ with $v(h+1)=v^0$ and $\Psi(u,v(u))\equiv\Psi(h+1,v^0)$. Hence all $J$ summaries stay constant along the path. Shrinking $\delta$ keeps each $v_i(u)$ in $(0,h+1)$, and the balancing papers never reach level $h+1$.

Finally, let $\mathbf{x}'$ be the record for $u_-=h+1-\delta/2$ and $\mathbf{x}$ the record for $u_+=h+1+\delta/2$. These two records indeed have identical $\sum_i\phi_j(x_i)$ for every $j$, but $H(\mathbf{x}')=h\ne h+1=H(\mathbf{x})$. Since papers with counts below $h+1$ can be added to make $n$ any sufficiently large value, this proves (i). \qed

\subsection{Restriction of part (ii) to power sums}

Note that for integer records there are smooth summaries that determine the record, and the conclusion of part (ii) does not extend to such summaries. For instance, the simple summary $\sum_i e^{X_i}$ determines an integer citation record, because $\sum_k a_k e^k=0$ with integer coefficients $a_k$ forces every $a_k=0$ by the well-known transcendence of $e$. For integer records the impossibility thus holds only for a restricted class of summaries such as the power sums, whereas part (i) covers every nondegenerate family, including $\sum_i e^{x_i}$, on real-valued records.

\section{Parametric examples}\label{supp:discrete}

The Pareto and zeta distributions belong to Hall's class \citep{hall1982}, whereas the geometric distribution has a light tail, so that it serves as a useful contrast. For these three distributions, Table~\ref{tbl:laws} lists the estimand and the leading asymptotic variances of $H_n$ and $\hat h_n$ and provides a useful check on the general rate of Theorem~1. %

\begin{table}[t]
\centering
\caption{Estimand and leading asymptotic variances of $H_n$ and $\hat h_n$. Pareto: $S(x)=x^{-\alpha}$ for $\alpha>0$. Zeta: $\Prob(X=k)=k^{-s}/\zeta(s)$ for $s>1$, with the Riemann zeta function $\zeta(s)=\sum_{k\ge1}k^{-s}$, $\alpha=s-1$, $C=1/\{(s-1)\zeta(s)\}$ and $V_s=\Var_s(\log X)$. Geometric: $\Prob(X=k)=\pi(1-\pi)^k$ for $0<\pi<1$, with $\lambda=-\log(1-\pi)$ and $W_0$ the principal branch of the Lambert function; $\Var(H_n)$ has no positive lower bound, but the ratio still tends to zero (Remark~\ref{rem:geom}).} %
\label{tbl:laws}
\footnotesize
\begin{tabular}{lllll}
\toprule
distribution & $h_n$ & $\Var(H_n)$ & $\Var(\hat h_n)$ & $\Var(\hat h_n)/\Var(H_n)$\\
\midrule
Pareto & $n^{1/(1+\alpha)}$ & $\sim\frac{h_n}{(1+\alpha)^2}$ & $\sim\frac{\alpha^2h_n^2\log^2 n}{(1+\alpha)^4n}$ & $\sim\frac{\alpha^2}{(1+\alpha)^2}\,n^{-\alpha/(1+\alpha)}\log^2 n$\\[1ex]
zeta & $(Cn)^{1/s}\{1+o(1)\}$ & $\sim\frac{h_n}{(1+\alpha)^2}$ & $\sim\frac{h_n^2\log^2 n}{(1+\alpha)^4nV_s}$ & $\sim\frac{C^{1/(1+\alpha)}}{(1+\alpha)^2V_s}\,n^{-\alpha/(1+\alpha)}\log^2 n$\\[1ex]
geometric & $W_0(\lambda n)/\lambda$ & $\mathcal{O}(1)$ & $\sim\frac{\pi^2\log^2 n}{(1-\pi)\lambda^4n}$ & $\to0$\\ %
\bottomrule
\end{tabular}
\end{table}

\begin{remark}[Examples]\label{rem:families}
The elasticity is explicit for the models considered here. For the Pareto, $\eta\equiv\alpha$. For the Lomax,
$\eta(x)=\alpha x/(\sigma+x)\to\alpha$.
For the Burr XII,
$\eta(x)=c_1c_2\,(x/\sigma)^{c_1}/\{1+(x/\sigma)^{c_1}\}\to\alpha$.
The discrete zeta distribution satisfies $k\,p(k)/S^-(k)\to s-1=\alpha$ (Corollary~\ref{cor:zeta}).
For the continuous models, condition (R2) of the main paper follows by differentiating the expansion
$\log h_n(\theta)=\{\log n+\log C(\theta)\}/\{1+\alpha(\theta)\}+o(1)$,
in which differentiation through $\alpha(\theta)$ contributes the factor $\log n$ and the tail constant $C(\theta)$ contributes a term of order one. Condition (R3) is the usual interior condition for maximum likelihood. For (R4), the curvature bound $\frac{d^2}{d\alpha^2}h_n=\mathcal{O}(h_n\log^2 n)$ shows that the squared $L^2$ norm of the quadratic delta-method term and the squared bias it induces are of relative order $\mathcal{O}(\log^2 n/n)$ compared with the leading variance, given moment control of $\hat\theta-\theta$. Additional model parameters change the constant $K_\theta$ of Theorem~1 of the main paper through $v_\alpha$. For the Lomax with $\theta=(\alpha,\sigma)$ and free scale $\sigma$, inverting the information matrix gives
\[
v_\alpha=(I^{-1})_{\alpha\alpha}=\alpha^2(1+\alpha)^2,
\]
which is $(1+\alpha)^2$ times the known-scale Pareto value. For the Burr XII, with parameter $\theta=(c_1,c_2,\sigma)$, the tail index is $\alpha=c_1c_2$, the tail constant $C=\sigma^\alpha$ and the gradient $\nabla_\theta\alpha=(c_2,c_1,0)$; the information matrix involves digamma functions, and $v_\alpha$ is not available in compact form. %
\end{remark}

\begin{figure}[t]
\centering
\includegraphics[width=0.7\linewidth]{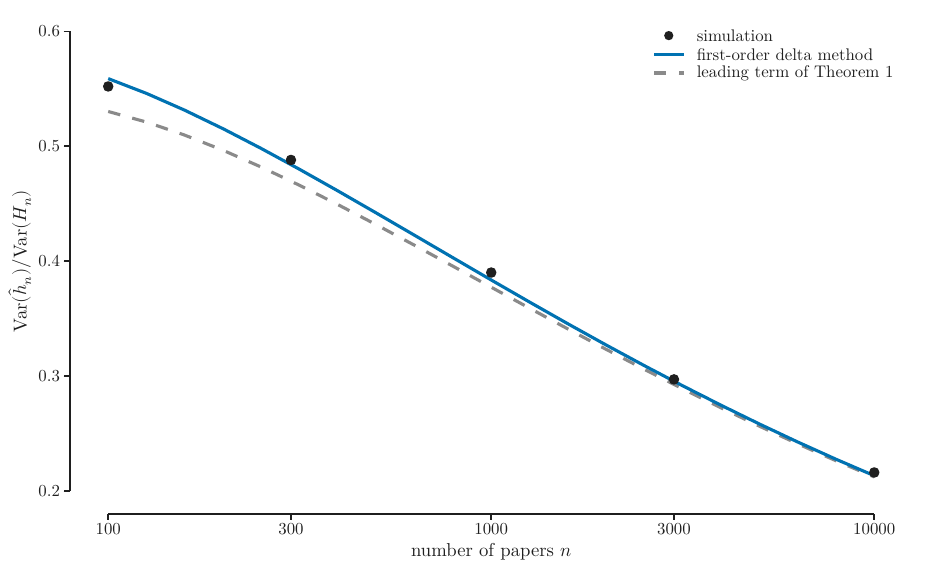}
\caption{Variance ratio $\Var(\hat h_n)/\Var(H_n)$ for Pareto citation counts with $\alpha=1$. Points: simulation ($B=8000$ replicates). Solid curve: first-order delta-method variance $(\frac{d}{d\alpha}h_n)^2\alpha^2/n$ over the exact $\Var(H_n)$. Dashed curve: leading term of Theorem~1 of the main paper.}
\label{fig:are}
\end{figure}

We find that simulated variance ratios for Pareto citation counts with $\alpha=1$ in Table~\ref{tbl:are} and Figure~\ref{fig:are} agree with the leading term of Theorem~1. The simulated bias of $\hat h_n$ is very small, at most $0.05$ in absolute value, and the exact bias of $H_n$, computed from the identities of Section~2 \citep[see also][]{pratelli2012}, lies between $-0.25$ and $-0.24$ (the biases calculated from the simulated means of $H_n$ in Table~\ref{tbl:are} differ from the exact bias only owing to Monte Carlo error). Hence, the mean squared error (MSE) ratio, from $0.54$ when $n=100$ to $0.22$ when $n=10^4$, is indeed close to the variance ratio. Dividing the first-order delta-method variance by the exact $\Var(H_n)$ of Section~2 \citep[see also][]{pratelli2012} gives an approximation to the simulated variance ratios that is more accurate than the leading term (solid curve in Figure~\ref{fig:are}).

\begin{table}[t]
\centering
\caption{Variance comparison for Pareto citation counts with $\alpha=1$, based on $B=8000$ replicates. Ratio: $\Var(\hat h_n)/\Var(H_n)$, simulated or from the leading term in Theorem~1 of the main paper.}
\label{tbl:are}
\begin{tabular}{rrrrrrr}
\toprule
$n$ & $h_n$ & mean $H_n$ (sim.) & $\Var(H_n)$ & $\Var(\hat h_n)$ & ratio (sim) & ratio (theory)\\
\midrule
100   & 10.00 & 9.75  & 2.392  & 1.322 & 0.552 & 0.530\\
300   & 17.32 & 17.08 & 4.211  & 2.054 & 0.488 & 0.470\\
1000  & 31.62 & 31.33 & 7.721  & 3.011 & 0.390 & 0.377\\
3000  & 54.77 & 54.51 & 13.612 & 4.042 & 0.297 & 0.293\\
10000 & 100.0 & 99.85 & 25.526 & 5.519 & 0.216 & 0.212\\
\bottomrule
\end{tabular}
\end{table}

Recall that, as in Section~2, the estimand for integer counts solves $nS^-(h)=h$. Since $S^-(k)=S(k-1)$, the roots obtained by interpolating $\log S^-$ and $\log S$ linearly between integers differ by at most one, which is negligible on the $h_n^{1/2}$ scale of the standard deviation of $H_n$ for regularly varying tails.

The zeta distribution, also known as the Zipf distribution, $\Prob(X=k)=k^{-s}/\zeta(s)$ for $k\ge1$, is the natural discrete counterpart of the Pareto.

\begin{corollary}[Zeta distribution]\label{cor:zeta}
For zeta($s$) citation counts, let $\hat s$ be the MLE, set to a fixed $s_0>1$ when every count equals one, assume the moment control of $\hat s-s$ required by conditions (R3) and (R4) of the main paper, and write $\alpha=s-1$ and $V_s=(\log\zeta)''(s)=\Var_s(\log X)$. Then
\[
\frac{\Var(\hat h_n)}{\Var(H_n)}\;\sim\;\frac{1}{(1+\alpha)^2V_s}\,\frac{h_n\log^2 n}{n}
\;\sim\;\frac{C^{1/(1+\alpha)}}{(1+\alpha)^2V_s}\,n^{-\alpha/(1+\alpha)}\log^2 n\;\to\;0,
\]
where $C=1/\{(s-1)\zeta(s)\}$. The constant in the second expression is $K_\theta$ of Theorem~1 of the main paper with $v_\alpha=1/V_s$. Substituting the Pareto values $C=1$ and $\Var\log X=1/\alpha^2$ recovers $\alpha^2/(1+\alpha)^2$.
\end{corollary}

\begin{proof}
Euler--Maclaurin summation gives
$S^-(k)=\zeta(s)^{-1}\sum_{j\ge k}j^{-s}\sim k^{-(s-1)}/\{(s-1)\zeta(s)\}$,
with tail index $\alpha=s-1$ and tail constant $C=1/\{(s-1)\zeta(s)\}$. The discrete analogue of the von Mises condition, $k\,p(k)/S^-(k)\to\alpha$, holds, which gives asymptotic normality and the variance formula~(1) of the main paper.

The MLE $\hat s$ solves $\Pn\log X=-(\log\zeta)'(\hat s)$ whenever some count exceeds one (when every count equals one, an event of probability $\zeta(s)^{-n}$, the likelihood has no finite maximizer and $\hat s=s_0$), and under the assumed moment control $n\Var(\hat s)\to1/V_s$. The tail expansion gives $h_n=(C\,n)^{1/s}\{1+o(1)\}$ with $C=C(s)$, and
\[
\frac{d}{ds}\log h_n=-s^{-2}\log(Cn)+s^{-1}C'(s)/C(s)+o(1)
=-\frac{\log n}{(1+\alpha)^2}+\mathcal{O}(1).
\]
The delta method therefore yields
$\Var(\hat h_n)\sim h_n^2\log^2 n/\{(1+\alpha)^4nV_s\}$.
Dividing by $\Var(H_n)$ and using $h_n/n\sim C^{1/(1+\alpha)}n^{-\alpha/(1+\alpha)}$ proves the result.
\end{proof}

\begin{figure}[t]
\centering
\includegraphics[width=0.85\linewidth]{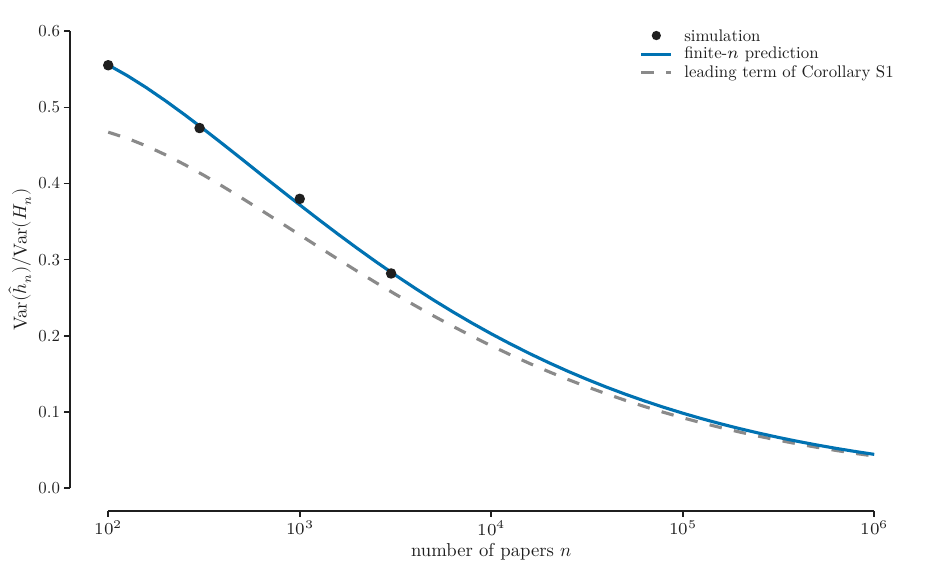}
\caption{Variance ratio $\Var(\hat h_n)/\Var(H_n)$ for zeta citation counts with $s=2$ and $\alpha=1$. Points: simulation ($B=8000$ replicates). Solid curve: finite-$n$ prediction $(\frac{d}{ds}h_n)^2/(nV_s)$ over the exact $\Var(H_n)$. Dashed curve: leading term of Corollary~\ref{cor:zeta}.}
\label{fig:zeta}
\end{figure}

In our simulations of zeta citation counts with $s=2$, using $B=8000$ replicates for $n=100$, $300$, $1000$ and $3000$, we find that the variance of $H_n$ grows with $n$ and that the variance ratio decreases at the predicted rate (Figure~\ref{fig:zeta}). The simulated ratio appears to approach the leading term from above. Relative to the Pareto case, convergence is slower, largely because of the order-one term in $\frac{d}{ds}\log h_n$, which contains $\log C$ as well as $C'(s)/C(s)$ and vanishes in the Pareto model, where $C=1$. Retaining this term and the exact variance of $H_n$ gives a predicted ratio closer to the simulated one for these record lengths (solid curve in Figure~\ref{fig:zeta}).

\begin{remark}[Geometric distribution]\label{rem:geom}
For the geometric distribution $\Prob(X=k)=\pi(1-\pi)^k$, the survival function is $S^-(k)=(1-\pi)^k$. Its continuous extension gives
$h_n=W_0(\lambda n)/\lambda\sim(\log n)/\lambda$,
with the principal branch $W_0$ of the Lambert function and the rate $\lambda=-\log(1-\pi)$. The elasticity at the estimand diverges,
$\eta(h_n)=\lambda h_n\sim\log n\to\infty$,
and hence condition (R1) of the main paper fails. The exceedance count $N_n(h_n)$ has standard deviation $\asymp h_n^{1/2}$, while $r\mapsto nS^-(r)-r$ has slope $-(1+\lambda h_n)$ at its root. Linearization therefore gives the scale
$h_n^{1/2}/(1+\lambda h_n)\sim1/(\lambda h_n^{1/2})\to0$,
compared with $h_n^{1/2}/(1+\alpha)\to\infty$ for regularly varying tails. The scale falls below one lattice unit, and $H_n$ concentrates on one or two integers near $h_n$ with $\Var(H_n)=\mathcal{O}(1)$. This variance has no positive lower bound. Writing $d_n=\operatorname{dist}(h_n,\Z)$, $\Var(H_n)\to0$ along sequences with $d_n\sqrt{h_n}\to\infty$, whereas $\Var(H_n)\asymp1$ along sequences with $d_n=\mathcal{O}(h_n^{-1/2})$.

The MLE $\hat \pi=1/(1+\bar X)$ satisfies $n\Var(\hat \pi)\to \pi^2(1-\pi)$, so $n\Var(\hat\lambda)\to \pi^2/(1-\pi)$. Differentiating $ne^{-\lambda h}=h$ gives $dh_n/d\lambda=-h_n^2/(1+\lambda h_n)$, and the delta method yields
\[
\Var(\hat h_n)\sim\frac{\pi^2h_n^4}{(1-\pi)\,n\,(1+\lambda h_n)^2}\sim\frac{\pi^2}{(1-\pi)\lambda^4}\,\frac{\log^2n}{n}.
\]
The ratio $\Var(\hat h_n)/\Var(H_n)$ is of order $n^{-1}\log^2n$ along sequences satisfying $\operatorname{dist}(h_n,\Z)=\mathcal{O}(h_n^{-1/2})$. Theorem~1 of the main paper does not apply, since $\Var(H_n)\not\to\infty$. However, perhaps surprisingly, the ratio still tends to zero. Write $k=\lceil h_n\rceil$ and $\delta=k-h_n\in[0,1)$, so that $N_n(k)$ is binomial with mean $h_ne^{-\lambda\delta}$. An application of Stirling's formula gives $\log\Prob\{N_n(k)=k\}=-h_n\{\lambda\delta-1+e^{-\lambda\delta}\}+\mathcal{O}(\log h_n)$ uniformly in $\delta$, and the term in braces is at most $\lambda-\pi$. Furthermore, since $\Var(H_n)\ge\Prob(H_n\ge k)\,\Prob(H_n<k)$, $\Prob(H_n\ge k)\ge\Prob\{N_n(k)=k\}$, and $\Prob(H_n<k)$ is bounded away from zero because the mean of $N_n(k)$ cannot be larger than $k$, we obtain $\Var(H_n)\ge\exp\{-(\lambda-\pi)h_n+\mathcal{O}(\log h_n)\}$, whereas $\Var(\hat h_n)\asymp h_n^2/n=h_ne^{-\lambda h_n}$. Hence the ratio $\Var(\hat h_n)/\Var(H_n)\le\exp\{-\pi h_n+\mathcal{O}(\log h_n)\}$ tends to zero. %
\end{remark}

\section{The winsorized plug-in estimator}\label{supp:winsor}

Capping $\log X$ in the estimating equation is a simple way to give the Pareto plug-in estimator bounded influence \citep{hampel1974}. Robust tail-index estimators based on trimmed or capped log-observations and on density-power-divergence weighting have become well established \citep{brazauskas2000,vandewalle2007,ghosh2017}. We use capping because efficiency and gross-error sensitivity then have convenient closed-form expressions, which makes the trade-off between them easy to describe.

Let $\tau>0$ be a cap on the log scale, and define the M-estimator $\hat\alpha_\tau$ by the estimating equation: %
\[
\Pn\min(\log X,\tau)=g(\hat\alpha_\tau;\tau),\qquad g(\alpha;\tau)=\E[\min(\log X,\tau)]=\alpha^{-1}(1-e^{-\alpha \tau}),
\]
where the expectation is taken under $\log X\sim\mathrm{Exp}(\alpha)$. Note that the estimating equation is Fisher-consistent under the model, and the winsorized plug-in estimator $\hat h_\tau=n^{1/(1+\hat\alpha_\tau)}$ will then estimate the same estimand $h_n$ as the uncapped plug-in estimator. As $\tau\to\infty$, the influence function of $\hat h_\tau$ converges pointwise to that of the MLE plug-in estimator. Let $g'(\alpha;\tau)=\partial_\alpha g(\alpha;\tau)$ be the derivative of $g$ in $\alpha$, and let $\chi=\alpha\tau$. We write the $\mathrm{Gamma}(1)$ and $\mathrm{Gamma}(2)$ distribution functions as
\[
G_0(\chi)=1-e^{-\chi},\qquad G_1(\chi)=1-(1+\chi)e^{-\chi}.
\]

\begin{proposition}[Winsorized plug-in estimator]\label{prop:frontier}
In the Pareto model, fix $\tau\in(0,\infty)$. Then:
\begin{enumerate}
\item[(i)] The influence function
$\IF(x;\hat\alpha_\tau)=\{\min(\log x,\tau)-g(\alpha;\tau)\}/g'(\alpha;\tau)$
is bounded, with gross-error sensitivity
$\mathrm{GES}_\tau=\alpha\,\max\{G_0(\chi),\;\chi-G_0(\chi)\}/G_1(\chi)<\infty$.
\item[(ii)] The asymptotic relative efficiency of $\hat h_\tau$ with respect to the MLE plug-in estimator is
$\mathrm{ARE}(\tau)=G_1(\chi)^2/\{2G_1(\chi)-G_0(\chi)^2\}$,
which increases strictly from $0$ to $1$ as $\chi$ increases from $0$ to $\infty$.
\item[(iii)] Relative to the empirical index,
$\Var(\hat h_\tau)/\Var(H_n)\sim\mathrm{ARE}(\tau)^{-1}\,\frac{\alpha^2}{(1+\alpha)^2}\,n^{-\alpha/(1+\alpha)}\log^2 n\to0$.
\end{enumerate}
\end{proposition}

\begin{proof}
The estimating function is $\psi(x;\alpha)=\min(\log x,\tau)-g(\alpha;\tau)$, so
$\IF(x;\hat\alpha_\tau)=\psi(x;\alpha)/g'(\alpha;\tau)$.
For exponentially distributed log citation counts, $g(\alpha;\tau)=\alpha^{-1}G_0$ and $g'(\alpha;\tau)=-\alpha^{-2}G_1$. Since $\min(\log x,\tau)\in[0,\tau]$, the range of $\psi$ is
$[-\alpha^{-1}G_0,\,\alpha^{-1}(\chi-G_0)]$,
and dividing its largest absolute value by $|g'|=\alpha^{-2}G_1$ gives~(i).

The first-order variance of the M-estimator is
$\Var(\hat\alpha_\tau)\sim\Var\{\min(\log X,\tau)\}/\{n\,g'^2\}$.
A direct calculation gives
$\E[\min(\log X,\tau)^2]=2\alpha^{-2}G_1$,
so $\Var\{\min(\log X,\tau)\}=\alpha^{-2}(2G_1-G_0^2)$. Comparing with the variance $\alpha^2/n$ of the MLE gives
$\mathrm{ARE}(\tau)=\alpha^2g'^2/\Var\{\min(\log X,\tau)\}=G_1^2/(2G_1-G_0^2)$.
Its derivative in $\chi$ has the sign of
\[
G_0^2-\chi^2e^{-\chi}=e^{-\chi}\{4\sinh^2(\chi/2)-\chi^2\}>0\qquad(\chi>0),
\]
and the limits at $0$ and $\infty$ are $0$ and $1$, which proves~(ii). The delta method through $h_n(\alpha)$ gives the same efficiency ratio for the two plug-in indices to first order, and combining it with Theorem~1 of the main paper proves~(iii).
\end{proof}

As the cap increases, efficiency increases, whereas the gross-error sensitivity $\mathrm{GES}_\tau$ of the capped tail-index estimator \citep{hampel1974} tends to infinity as the cap approaches either end of the range of caps. For small $\chi$, the derivative $g'$ vanishes like $\chi^2$, whereas the range of $\psi$ shrinks only like $\chi$, and hence $\mathrm{GES}_\tau\sim2\alpha/\chi\to\infty$. In the other limit, as $\tau\to\infty$, capping becomes rare, with probability $e^{-\chi}$, and $\mathrm{GES}_\tau\sim\alpha(\chi-1)\to\infty$.

The gross-error sensitivity is minimized where the two terms of the maximum in~(i) are equal to each other, that is, at the positive root of $\chi=2(1-e^{-\chi})$:
\[
\chi_\star=2+W_0(-2e^{-2})\approx1.5936,
\]
with $W_0$ as in Remark~\ref{rem:geom}. On $(0,\chi_\star)$ the ratio $\mathrm{GES}_\tau/\alpha$ is $G_0/G_1$, and $(G_0/G_1)'=e^{-\chi}(1-e^{-\chi}-\chi)/G_1^2<0$; on $(\chi_\star,\infty)$ it is $(\chi-G_0)/G_1$, and $\{(\chi-G_0)/G_1\}'=e^{-\chi}\{4\sinh^2(\chi/2)-\chi^2\}/G_1^2>0$ by the inequality in the proof of~(ii). Caps below $\tau_\star=\chi_\star/\alpha$ have lower efficiency as well as larger gross-error sensitivity than $\tau_\star$, and only the caps $\tau\ge\tau_\star$ are not dominated. Along these caps, raising the cap increases efficiency and gross-error sensitivity together. This ordering also holds for the winsorized plug-in estimator $\hat h_\tau$, since the influence function of $\hat h_\tau$ differs from that of $\hat\alpha_\tau$ only by the factor $dh_n/d\alpha$.

For a large cap the efficiency loss has a simple expansion
\[
1-\mathrm{ARE}(\tau)=2e^{-\alpha\tau}+\mathcal{O}(\tau^2e^{-2\alpha\tau}).
\]
If the cap is the $q$-quantile of $\log X$, so that $\alpha\tau=-\log(1-q)$, the loss in asymptotic relative efficiency is then approximately $2(1-q)$. For $q=0.95$ the exact formula gives $\mathrm{ARE}\approx0.917$, and $0.90$ is thus a reasonable first-order approximation. In the Pareto simulation of Table~\ref{tbl:tradeoff} ($\alpha=1$, $n=1000$), a cap equal to the $0.95$ sample quantile retains roughly $92\%$ of the efficiency of the uncapped plug-in estimator.

In practice the cap will typically be a sample quantile $\hat\tau$. Under the model, $\E[\partial_\tau\psi(X;\alpha)]=\Prob(\log X>\tau)-e^{-\alpha\tau}=0$. The estimating equation is thus not sensitive to a first-order error in the cap. Under stochastic equicontinuity conditions for Z-estimators \citep[Chapter~5]{vandervaart1998}, a $\sqrt n$-consistent cap leaves the asymptotic variance unchanged. Unfortunately, these conditions have not been verified here, and we leave it open whether they hold. However, a data-dependent cap changes the effect of contamination (Remark~\ref{rem:cap}).

\begin{remark}[Upper breakdown point]\label{rem:cap}
Let $\hat\tau$ be the sample $q$-quantile of $\log X_1,\dots,\log X_n$, and suppose that a fraction $\varepsilon$ of the counts is replaced by the value $M$. If $\varepsilon<1-q$, then $\hat\tau$ is approximately the $\{q/(1-\varepsilon)\}$-quantile of the uncontaminated log citation counts, each contaminated count contributes at most $\hat\tau$ to the estimating equation, and the change in $\hat\alpha_{\hat\tau}$ is bounded uniformly in $M$. If $\varepsilon>1-q$, then $\hat\tau=\log M$, the contaminated counts enter uncapped, and $\hat h_{\hat\tau}\to n$ as $M\to\infty$, as for the uncapped plug-in estimator. The quantile-capped plug-in estimator therefore has asymptotic upper breakdown point $1-q$ under upward replacement contamination; at $\varepsilon=1-q$ the outcome depends on the finite-sample quantile convention. A fixed cap $\tau$ instead bounds the contribution of every count regardless of $\varepsilon$.
\end{remark}

\begin{figure}[t]
\centering
\includegraphics[width=0.72\linewidth]{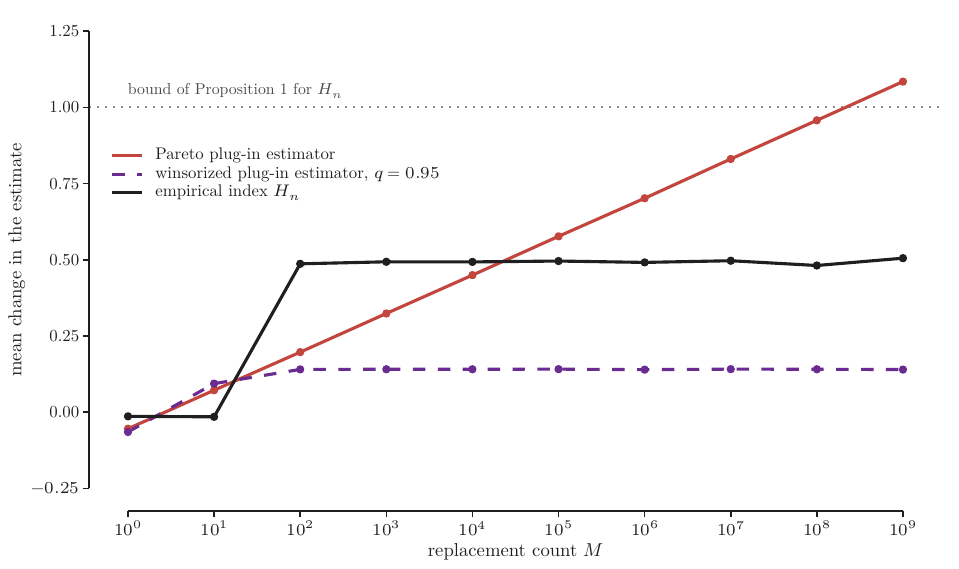}
\caption{Mean change in each estimator when one citation count is replaced by $M$, for Pareto citation counts with $\alpha=1$ and $n=1000$, over $B=8000$ replicates. The winsorized plug-in estimator caps each $\log X_i$ at the $0.95$ sample quantile of $\log X_1,\dots,\log X_n$.}
\label{fig:single}
\end{figure}

For a single replaced count, as in Section~3.2, the mean change in each estimator is plotted in Figure~\ref{fig:single}: a count of $10^9$ moves the uncapped plug-in estimator by about one, and $H_n$ by at most one.

\begin{figure}[t]
\centering
\includegraphics[width=0.75\linewidth]{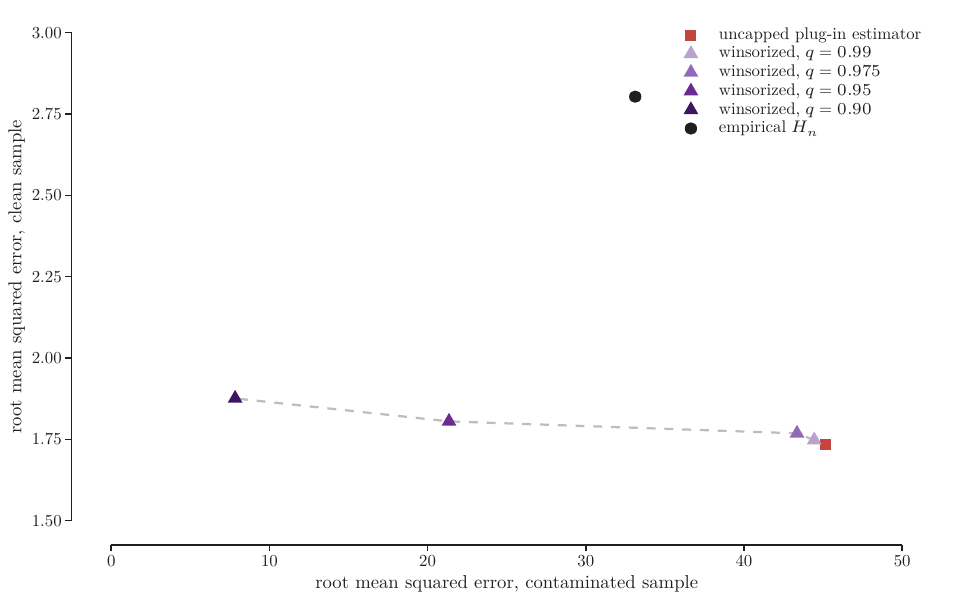}
\caption{Clean-sample against contaminated-sample RMSE in the design of Table~\ref{tbl:tradeoff}, with the additional cap $q=0.975$.}
\label{fig:tradeoff}
\end{figure}

We compare root mean squared errors (RMSE) on clean samples to those under contamination, in which a random $5\%$ of citation counts are multiplied by $10^6$ in each replicate (see Table~\ref{tbl:tradeoff} and Figure~\ref{fig:tradeoff}). The results of Table~\ref{tbl:tradeoff} agree with Remark~\ref{rem:cap}, although the remark replaces the contaminated counts by a common value $M$ rather than multiplying them as in the simulation; in either case contaminated counts are very likely to exceed every clean count. %

For the $q=0.90$ cap, the upper-tail probability $1-q=0.10$ exceeds the contaminated fraction, and this cap has the smallest contaminated RMSE, $7.8$, against at least $21.4$ for every other estimator. In this design the $q=0.90$ cap can thus be regarded as a reasonable choice, since its clean RMSE, $1.88$, is close to the $1.73$ of the uncapped plug-in estimator. For the $q=0.95$ cap the contaminated fraction equals the upper breakdown point, and the contaminated RMSE rises to $21.4$. Furthermore, above its breakdown point, the $q=0.99$ cap has contaminated RMSE $44.4$, close to the $45.2$ of the uncapped plug-in estimator. Note that contamination can also increase the empirical index, although each contaminated count can raise it by at most one. Proposition~1 of the main paper, applied to each contaminated count in turn, bounds the change by $\varepsilon n$, and the contaminated RMSE of $H_n$ in Table~\ref{tbl:tradeoff} ($33.1$) is of this order. %

\begin{table}[t]
\centering
\caption{RMSE under clean and contaminated Pareto samples ($\alpha=1$, $n=1000$, $h_n\approx31.6$, $B=8000$ replicates). Contamination multiplies the citation counts of a randomly selected $5\%$ of papers by $10^6$ in each replicate. RMSE is measured against $h_n$. Winsorized caps are the sample $q$-quantiles of $\log X$, recomputed for each sample.}
\label{tbl:tradeoff}
\begin{tabular}{lrr}
\toprule
estimator & clean RMSE & contaminated RMSE\\
\midrule
uncapped plug-in & 1.73 & 45.2\\
empirical $H_n$ & 2.80 & 33.1\\
winsorized, $q=0.90$ & 1.88 & 7.8\\
winsorized, $q=0.95$ & 1.81 & 21.4\\
winsorized, $q=0.99$ & 1.75 & 44.4\\
\bottomrule
\end{tabular}
\end{table}

\section{Data-driven choice of \texorpdfstring{$k$}{k} and simulations}\label{supp:randomk}
In Proposition~4 the Hill--Weissman plug-in estimator \citep{hill1975,weissman1978} uses $k=\lfloor\kappa h_n\rfloor$, a value that depends on the unknown estimand. Since $h_n$ cannot be observed, the version used in practice takes $k=\lfloor\kappa H_n\rfloor$, a value that is computed from the same sample as the order statistics, and Lemma~\ref{lem:random-k} shows that this choice leaves the limit of Proposition~4 unchanged under its stated conditions.

\begin{lemma}[Random choice of $k$]
\label{lem:random-k}
Let the continuous citation distribution satisfy Assumption~2 of the main paper, with
$\gamma=1/\alpha$, and fix $\kappa>1$.  Suppose that the conditions of
Proposition~4 of the main paper hold, namely $k_n=\lfloor\kappa h_n\rfloor$ and
$\sqrt{k_n}\,A(n/k_n)\to0$, and suppose that the empirical index satisfies
$(H_n-h_n)/h_n^{1/2}=\mathcal{O}_p(1)$, which holds under the von Mises condition by the central limit theorem of \citet{beirlant2010}.
Put $\hat k_n=\lfloor\kappa H_n\rfloor$.  Then
\[
 \sqrt{k_n}\left\{\log\hat h^{\mathrm W}_{\hat k_n}
              -\log\hat h^{\mathrm W}_{k_n}\right\}
 \longrightarrow 0\qquad\text{in probability}.
\]
Hence, Proposition~4 of the main paper remains valid with
$k_n$ replaced by $\hat k_n$.
\end{lemma}

\begin{proof}
Write $k=k_n$, $\ell_n=\log h_n$, and, for $s$ in a compact
neighborhood $I$ of one, let $m_s=\lfloor ks\rfloor$ and
\[
 Q_n(s)=\log X_{(m_s+1)}-\log U(n/m_s),\qquad
 G_n(s)=\hat\gamma_{m_s}-\gamma .
\]
The joint tail-quantile-process and Hill-process approximation gives,
under Assumption~2 and $\sqrt{k}A(n/k)\to0$,
\[
 \sqrt{k}\{Q_n(\,\cdot\,),G_n(\,\cdot\,)\}
 \rightsquigarrow \{Q(\,\cdot\,),G(\,\cdot\,)\}
 \quad\text{in }\ell^\infty(I),
\]
where the limit has almost surely continuous paths. The Hill process is an
integral functional of the tail quantile process, so this follows from the
weighted approximation of \citet[Theorem~2.4.8]{dehaan2006}, as in the proof of
their Theorem~3.2.5; see also \citet{dreesdehaanresnick2000} for the Hill
estimator as a process in $k$.  Hence, for every fixed $M<\infty$,
\begin{equation}\label{eq:random-k-equi}
 \sup_{|s-1|\le M k^{-1/2}}\sqrt{k}
 \bigl\{|Q_n(s)-Q_n(1)|+|G_n(s)-G_n(1)|\bigr\}=o_p(1).
\end{equation}
This uniform statement concerns the common sample and therefore
neither requires nor asserts independence of $H_n$ and the order
statistics.

By continuity, $h_n=U(n/h_n)$.  Uniform second-order regular variation,
with $m_s/h_n$ in a compact subset of $(0,\infty)$, gives
\[
 \varrho_n(s):=\log U(n/m_s)+\gamma\log m_s-(1+\gamma)\ell_n
       =\mathcal{O}\{A(n/h_n)\}=o(k^{-1/2})
\]
uniformly in $s\in I$; here $A(n/h_n)\asymp A(n/k)$ because
$k/h_n\to\kappa$.  Reparametrizing the Weissman estimator yields the
exact identity
\[
 \log\hat h^{\mathrm W}_{m_s}-\ell_n
 =
 \frac{\varrho_n(s)+Q_n(s)+G_n(s)c_n(s)}
      {1+\gamma+G_n(s)},\qquad
 c_n(s)=\log(m_s/h_n).
\]
Uniformly for $s\in I$, $c_n(s)=\mathcal{O}(1)$ and
$c_n(s)-c_n(1)=\log s+\mathcal{O}(k^{-1})$.  Hence, by
\eqref{eq:random-k-equi}, for $|s-1|\le M k^{-1/2}$ the difference
between the last display at $s$ and at one is $o_p(k^{-1/2})$,
because the first-order change $-\gamma\log s$ in $\log U(n/m_s)$ is canceled
by the change $+\gamma\log s$ in $\gamma\log m_s$, while the remaining
tail-quantile and Hill-process increments are stochastically
equicontinuous.

Finally, the condition $(H_n-h_n)/h_n^{1/2}=\mathcal{O}_p(1)$ implies
\[
 \frac{\hat k_n}{k_n}
 =1+\mathcal{O}_p(h_n^{-1/2})
 =1+\mathcal{O}_p(k_n^{-1/2}).
\]
Taking $s=\hat k_n/k_n$ in the preceding uniform conclusion proves the
claimed $o_p(1)$ result.  Proposition~4 of the main paper,
$\hat k_n/k_n\to1$, and the delta method then give its stated normal
limit with $\hat k_n$ in place of $k_n$.
\end{proof}

In Table~\ref{tbl:semi} we list the simulated MSEs of $\hW$ and of the misspecified Pareto plug-in estimator of Section~4, relative to that of $H_n$; a summary can be found in Sections~4 and~4.1. As expected from Proposition~3, the ratio of the Pareto plug-in estimator grows with $n$ under the two distributions for which it is misspecified, and more rapidly for Lomax counts than for Burr XII counts. However, for $\kappa=16$ the ratios of $\hW$ under the Lomax and Burr XII distributions lie between $1.24$ and $4.78$, far above the prediction. These values of $k$ lie between $0.1n$ and $0.5n$, and an excess of this size is consistent with non-negligible second-order effects, since the condition $\sqrt k\,A(n/k)\to0$ of Proposition~4 makes the asymptotic bias vanish only in the limit. Under the Pareto distribution, which has no second-order term, the ratios stay near the prediction.

\begin{table}[t]
\centering
\caption{MSE of $\hW$ relative to $H_n$ for $k=\mathrm{round}(\kappa h_n)$ ($B=4000$ replicates), with the prediction $(1+\log^2\kappa)/\kappa$ of Proposition~4 of the main paper. Lomax: $S(x)=(1+x)^{-1}$. Burr XII: $S(x)=(1+x^{0.3})^{-10/3}$, so $\alpha=1$ and $\beta=0.3$, outside the condition $\beta>1/2$ of Section~4.1 of the main paper. Last column: Pareto plug-in estimator of Section~4 of the main paper.}
\label{tbl:semi}
\begin{tabular}{lrrrrrrr}
\toprule
& & & \multicolumn{4}{c}{$\hW$, $\kappa$} & Pareto\\
\cmidrule(lr){4-7}
distribution & $n$ & $h_n$ & 2 & 4 & 8 & 16 & plug-in\\
\midrule
prediction & & & 0.74 & 0.73 & 0.67 & 0.54 & \\
\addlinespace
Pareto & 1000  & 31.6  & 0.70 & 0.69 & 0.62 & 0.51 & 0.38\\
       & 10000 & 100.0 & 0.71 & 0.70 & 0.64 & 0.53 & 0.21\\
Lomax  & 1000  & 31.1  & 0.73 & 0.69 & 0.72 & 4.78 & 4.92\\
       & 10000 & 99.5  & 0.75 & 0.73 & 0.70 & 1.24 & 69.1\\
Burr XII & 1000  & 17.6  & 0.74 & 0.64 & 0.72 & 4.52 & 0.65\\
       & 10000 & 65.9  & 0.78 & 0.70 & 0.75 & 4.49 & 3.78\\
\bottomrule
\end{tabular}
\end{table}

\section{Details of the simulation study}\label{supp:sim}

\paragraph{Distributions.} All distributions generate integer counts, and each discretized distribution is defined by $X=\lfloor Y\rfloor$, so that $\Prob(X\ge k)=\Prob(Y\ge k)$ for integer $k$. The Burr XII benchmark \citep{burr1942} has $\Prob(Y\ge y)=\{1+(y/\sigma)^{c_1}\}^{-c_2}$; the NB2 benchmark, a model used by \citet{cerchiello2016}, has mean $\mu_N$ and variance $\mu_N+\mu_N^2/r_N$; the Poisson--lognormal distribution has $X\mid\Lambda\sim\mathrm{Poisson}(\Lambda)$ and $\log\Lambda\sim N(\mu_L,\sigma_L^2)$. The highly cited mixture is a mixture of Burr XII$(1.5,c_2,\sigma)$ with weight $0.9$ and a highly cited component Burr XII$(1.5,2/3,5\sigma)$, of tail index $1$, with weight $0.1$. The zero-inflated distribution is a mixture of a point mass at zero, with weight $0.3$, and a Poisson--lognormal distribution. The paper-age distribution is given by $X\mid\mathrm{age},Q\sim\mathrm{Poisson}\{Q(1-e^{-\mathrm{age}/4})\}$ with the paper age uniform on $\{1,\dots,15\}$ and $\log Q\sim N(\mu_L,\sigma_L^2)$. The slow-convergence distribution is defined by
\[
\Prob(Y\ge y)=(1+y/\sigma)^{-1.2}\{1+(1+y/\sigma)^{-0.3}\}/2.
\] The clustered-paper distribution has the same marginal as the Poisson--lognormal distribution, where $\log\Lambda=\mu_L+u+\xi$ for a line effect $u\sim N(0,0.3\sigma_L^2)$ shared by five papers (the last line of a record holds any remaining papers) and $\xi\sim N(0,0.7\sigma_L^2)$.

In Table~\ref{tbl:calib} we list the calibrated parameters; $S^-$ and the population indices $h_n$ have been computed in closed form, by finite sums or by adaptive quadrature to a relative tolerance of $10^{-10}$ or less. Within a group, the scale parameter ($\sigma$ for the Burr XII distribution, the highly cited mixture and the slow-convergence distribution, $\mu_N$ for the NB2 distribution and $e^{\mu_L}$ for the Poisson--lognormal, zero-inflated, paper-age and clustered-paper distributions) has log-scale standard deviation $0.5$, as in Section~5.1. The shape parameters ($c_1$ and $c_2$, of the main component for the highly cited mixture; $r_N$; $\sigma_L$; the tail index of the slow-convergence distribution, centered at $1.2$) also vary within a group, and their log-scale standard deviation is taken to be $\omega$.

\begin{table}[h]
\centering\small
\caption{Calibrated parameters of the simulated distributions. Calibration targets: $h_n/n=0.44$ at $n=16$ or $0.20$ at $n=64$, and a ratio of the $0.9$ and $0.5$ quantiles equal to $3.8$ for the distributions marked $*$, where a quantile $q_p$ solves $\tilde S(q_p)=1-p$ for the survival function $\tilde S$ obtained by interpolating $\log S^-$ linearly between integers (the generalized inverse $F^{\leftarrow}$ gives the ratio $22/6\approx3.67$ for the Burr XII benchmark), and $3.8$ is equal to the median over the habilitation records of the ratio of sample quantiles interpolated linearly between order statistics, records with sample median zero excluded; the other distributions are calibrated to $h_n/n$ only, since a component with tail index near one or a mass of structural zeros implies a larger quantile ratio. Achieved quantile ratio, implied proportion of uncited papers and tail index where it exists.}
\label{tbl:calib}
\begin{tabular}{llrrrr}
\toprule
distribution & calibration & parameters & quantile ratio & $\Prob(X=0)$ & tail index\\
\midrule
Burr XII$^*$ & $n=16$ & $c_1=1.5$, $c_2=1.205$, $\sigma=7.15$ & 3.80 & 0.060 & 1.81\\
 & $n=64$ & $c_1=1.5$, $c_2=1.204$, $\sigma=6.43$ & 3.80 & 0.069 & 1.81\\
NB2$^*$ & $n=16$ & $\mu_N=8.68$, $r_N=0.810$ & 3.80 & 0.136 & --\\
 & $n=64$ & $\mu_N=7.38$, $r_N=0.808$ & 3.80 & 0.154 & --\\
Poisson--lognormal$^*$ & $n=16$ & $\mu_L=1.710$, $\sigma_L=1.067$ & 3.80 & 0.069 & --\\
 & $n=64$ & $\mu_L=1.577$, $\sigma_L=1.071$ & 3.80 & 0.083 & --\\
highly cited & $n=16$ & $c_2=1.205$, $\sigma=6.21$ & 5.60 & 0.066 & 1.00\\
 & $n=64$ & $c_2=1.204$, $\sigma=4.81$ & 5.59 & 0.094 & 1.00\\
zero-inflated & $n=16$ & $\mu_L=2.254$, $\sigma_L=1.067$ & 5.67 & 0.321 & --\\
 & $n=64$ & $\mu_L=1.883$, $\sigma_L=1.071$ & 5.69 & 0.338 & --\\
paper-age$^*$ & $n=16$ & $\mu_L=2.018$, $\sigma_L=1.013$ & 3.80 & 0.074 & --\\
 & $n=64$ & $\mu_L=1.883$, $\sigma_L=1.016$ & 3.80 & 0.088 & --\\
slow convergence & $n=16$ & $\sigma=8.35$ & 6.87 & 0.141 & 1.20\\
 & $n=64$ & $\sigma=5.48$ & 6.86 & 0.202 & 1.20\\
clustered papers$^*$ & $n=16$ & as Poisson--lognormal & 3.80 & 0.069 & --\\
 & $n=64$ & as Poisson--lognormal & 3.80 & 0.083 & --\\
\bottomrule
\end{tabular}
\end{table}

\paragraph{Fits.} Each working model is fitted by bounded multi-start maximization of the likelihood of the discretized model. The four or more starting values include an initial value from the method of moments, and the optimizer is restarted from the best point when it fails to converge. A fit is treated as undefined when the optimizer fails or when it returns an estimate of a log-parameter that lies within $0.05$ of its bound, except that a zero-truncated Burr XII fit is retained when the scale reaches its lower bound, since the limiting distribution is the Pareto distribution. The box bounds are $\alpha\in[0.05,20]$ (Pareto), $\mu\in[-10,15]$, $\sigma\in[0.05,10]$ (lognormal), $c_1\in[0.05,20]$, $c_2\in[0.01,50]$, $\sigma\in[10^{-3},10^{6}]$ (Burr XII), $r_N\in[0.01,10^{3}]$ and $\mu_N\in[10^{-3},10^{5}]$ (NB2). %

The partially pooled fit maximizes the record's log-likelihood plus a bivariate normal log-density of $(\log c_1,\log c_2)$ with mean $\hat\mu$ and covariance $\hat\Sigma$. The mean $\hat\mu$ and the sample covariance of the donors' estimates are computed from donors restricted to those for which the negative log-likelihood has a positive definite Hessian at their estimate, and $\hat\Sigma$ is obtained by subtracting the mean of the shape blocks of the inverses of these (full) Hessians from this covariance and then raising every eigenvalue of the resulting matrix below $10^{-4}$ to $10^{-4}$. This correction has to be made to account for the noise in the donors' own estimates. In addition, the fit can be computed only if $10$ or more such donors are available. For records with $n\le32$, the per-record Burr XII fit can be computed for a median of $43\%$ of records across scenarios (see also Section~5.2), the partially pooled fit for a median of $85\%$ (minimum $3\%$), the Hill--Weissman plug-in estimator for a median of about $2\%$, and each of the other plug-in estimators for more than $94\%$ in every scenario. Failures are thus concentrated in the per-record Burr XII fit as well as in the Hill--Weissman plug-in estimator, and both are seriously limited on short records. In the $n=16$ calibration with $\omega=0.3$, the Hill--Weissman plug-in estimator can be computed for $10$ to $58\%$ of records when $n=64$ and for $50$ to $94\%$ when $n=128$.

\paragraph{Mean squared error.} We estimate MSEs as averages of $(T-h_n)^2$ over all records of a scenario, using the $h_n$ of each record's own unit as the target and $H_n$ in place of an undefined plug-in estimator. Groups were added in blocks of $150$, up to $600$, until the Monte Carlo standard error of every ratio between $0.8$ and $1.25$ was below $0.02$ or $600$ groups were reached. In addition, the Monte Carlo standard error of a ratio of MSEs is computed by the delta method from sums of squared errors over the records within each group, treating groups as independent replicates, which is appropriate because groups are simulated independently, whereas pooled estimators share donors within each group. This standard error is bounded by $0.048$ for ratios between $0.8$ and $1.25$, by $0.044$ for ratios below $0.8$, and by $13.4\%$ of the ratio for ratios above $1.25$. In the $n=16$ calibration with $\omega=0.3$, the only ratios of the Pareto plug-in estimator below one are $0.91$ under the slow-convergence distribution with $n=64$ and $0.94$ under the clustered-paper distribution with $n=32$.

\begin{figure}[h]
\centering
\includegraphics[width=\linewidth]{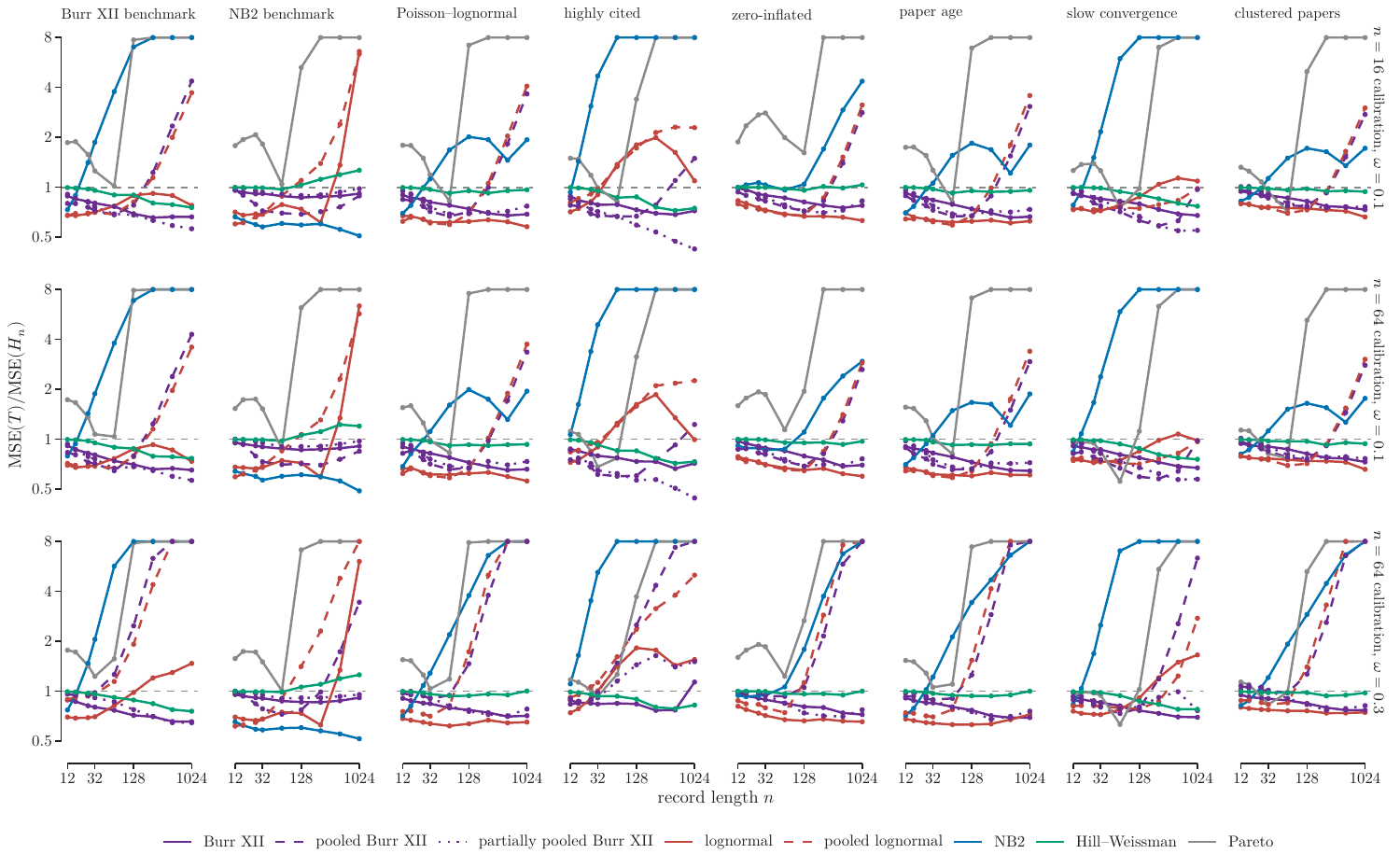}
\caption{Ratio of the MSE of each estimator to that of $H_n$ in the three combinations of calibration and $\omega$ not shown in Figure~2 of the main paper. Values above $8$ are drawn at $8$.}
\label{fig:simsupp}
\end{figure}

\paragraph{Other calibrations.} The MSE ratios in the other three combinations of calibration and shape heterogeneity can be seen in Figure~\ref{fig:simsupp}. We find that the ratios in the $n=64$ calibration are generally close to those in the $n=16$ calibration for a given $n$, and $\omega=0.1$ gives larger crossover lengths for the pooled plug-in estimators. We also simulated an alternative design, in which record lengths vary within a group: each unit's record length is $\max\{8,\mathrm{round}(n e^{0.5z})\}$ where $z\sim N(0,1)$, for nominal $n\in\{16,64,256\}$ and $\omega=0.3$. This design gives the lognormal plug-in ratios below one except under the highly cited mixture and the slow-convergence distribution and, when $n=256$, the Burr XII benchmark. The ratios of the pooled estimators cross one at smaller $n$ than for equal record lengths (when $n=64$, the pooled lognormal ratio lies between $0.80$ and $2.00$). With record lengths varying within a group, the partially pooled Burr XII ratio lies between $0.93$ and $1.04$ when $n=16$ and below one when $n=256$ except under the highly cited mixture and, in the $n=64$ calibration, the slow-convergence distribution.

\section{Details of the application}\label{supp:asn}

We report here an analysis of the sensitivity of the plug-in changes to the treatment of the deadline-year citations, as well as the stability of the empirical decisions under resampling of a candidate's own papers. The applications are those of the deposit of \citet{bologna2021data}, and their citation counts are taken from OpenAlex \citep{priem2022openalex} as in the main paper. %

\paragraph{Sensitivity.} For each of three treatments of the deadline-year citations (exclusion, proration and inclusion in full), we count the decisions that the pooled and partially pooled Burr XII plug-in estimators change relative to $\ind\{H_n\ge t\}$ (Table~\ref{tbl:asnsens}). Under $H_n$, the proportion of applications passing the $h$-threshold is $0.50$, $0.60$ and $0.70$ when these citations are excluded, prorated and included in full, respectively. Across these treatments, the number of decisions moved to fail ranges from $299$ to $568$. In every case far more changes are from pass to fail than from fail to pass. %

\paragraph{Decision stability.} For each of the $4603$ records we draw $500$ resamples, each of $n$ papers drawn with replacement from the record's $n$ papers, to record how often the empirical decision $\ind\{H_n^*\ge t\}$ of the resample differs from $\ind\{H_n\ge t\}$; averaged over records, this proportion is $0.31$ for $H_n=t$, $0.32$ for $H_n=t-1$, $0.14$ for $H_n=t+1$, $0.11$ for $H_n=t-2$ and $0.17$ overall. The randomized index $H_n+U$ of Section~6.2, with $U$ uniform on $(-1/2,1/2)$, is expected to change half of the decisions for $H_n=t$ ($51.6\%$ in the seeded realization) and none elsewhere. Among the applications with $H_n=t$, those that the pooled Burr XII estimator moves to fail have median record length $18$, against $15$ for those it keeps. They also have resampled decisions that differ from the empirical decision more often (mean proportion $0.35$ against $0.28$). The exact binomial rule of Section~7, at level $0.05$, certifies a pass when the exact one-sided binomial test rejects $S^-(t)\le t/n$ and a fail when it rejects $S^-(t)\ge t/n$, otherwise leaving the decision undecided. This rule leaves undecided $93\%$ of the applications with $H_n=t\pm1$ and $99.6\%$ of those with $H_n=t$ (script \texttt{R/asn\_noise\_floor.R}, seed $4901$). %

\begin{table}[h]
\centering\small
\caption{Decisions changed relative to $\ind\{H_n\ge t\}$ ($4603$ applications) when the citations of the deadline year are excluded, prorated or included in full.}
\label{tbl:asnsens}
\begin{tabular}{lrrrr}
\toprule
deadline-year citations & pass rate of $H_n$ & estimator & pass to fail & fail to pass\\
\midrule
excluded & 0.500 & pooled Burr XII & 521 & 119\\
 & & partially pooled & 472 & 133\\
prorated & 0.604 & pooled Burr XII & 568 & 104\\
 & & partially pooled & 471 & 128\\
included & 0.697 & pooled Burr XII & 353 & 88\\
 & & partially pooled & 299 & 101\\
\bottomrule
\end{tabular}
\end{table}

\bibliographystyle{plainnat}
\bibliography{references}